%% file: main.tex
\documentclass{article}
\usepackage{iclr2027_conference,times}

\usepackage{hyperref}
\usepackage{url}
\usepackage{tabularx}
\usepackage{graphicx}

\title{\texorpdfstring{\raisebox{-0.2em}{\includegraphics[height=1.15em]{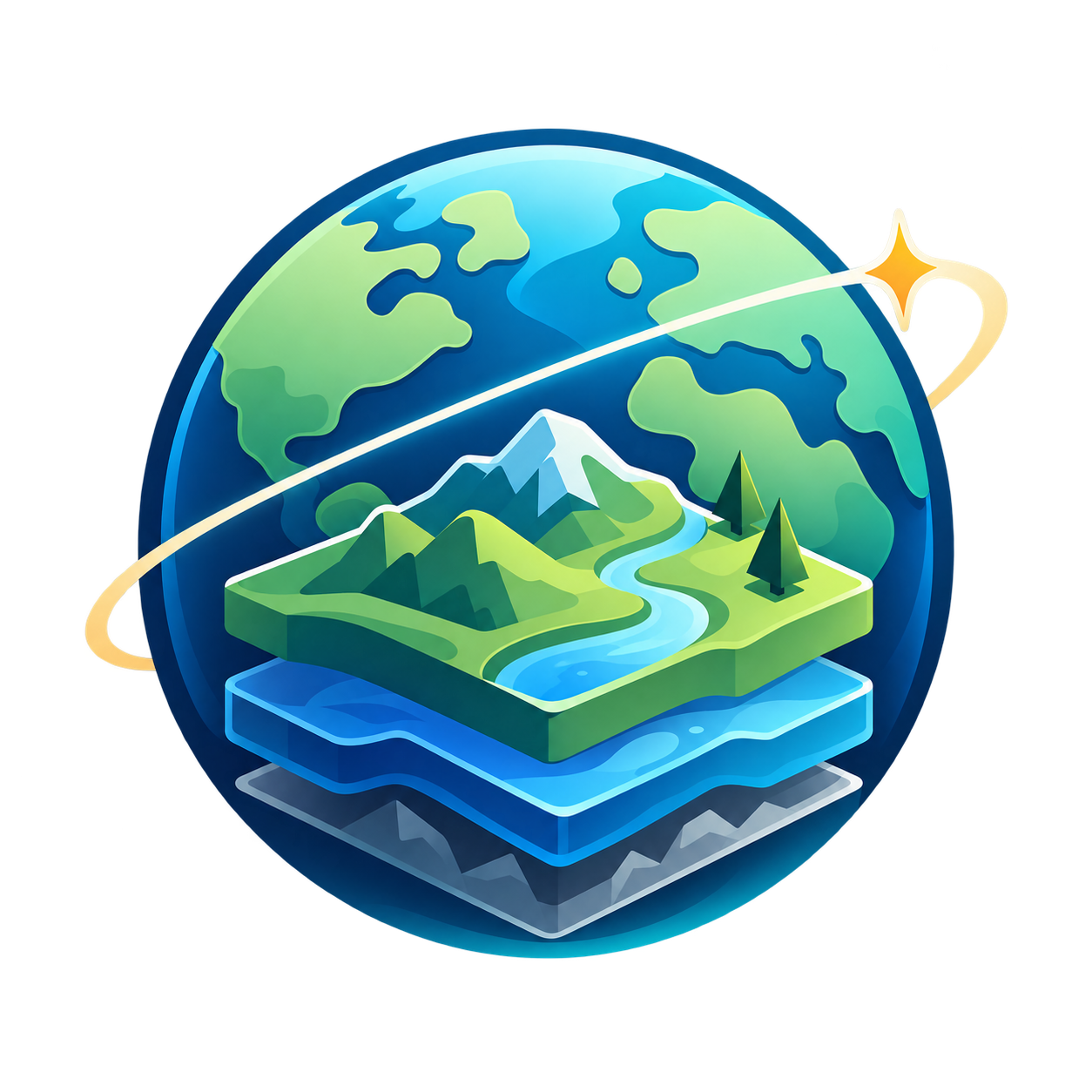}}\hspace{0.25em}}{}GameCrafter: An Agentic Framework for Multi-Gameplay Game World Generation}

\author{Zhiyang Deng$^{1,2,\dagger}$, Xiyao Deng$^{1,2,\dagger}$, Yeying Jin$^{1,2,\ddagger*}$ \\
$^{1}$Tencent, $^{2}$National University of Singapore}

\iclrfinalcopy

\usepackage{booktabs,array,amsmath,xcolor}
\usepackage{caption,float}
\newcolumntype{Y}{>{\raggedright\arraybackslash}X}
\newcolumntype{P}[1]{>{\raggedright\arraybackslash}p{#1}}
\newcommand{\gc}[1]{\texttt{\small #1}}
\newcommand{\gcpara}[1]{\noindent\textbf{#1}\enspace}
\newcommand{\gcpage}{\clearpage}
\newcommand{\gcappendixsetup}{%
  \captionsetup{font=small,labelfont=bf,skip=5pt}%
  \setlength{\parskip}{3pt}%
  \setlength{\parindent}{1em}%
  \setlength{\textfloatsep}{12pt}%
  \setlength{\intextsep}{9pt}%
  \setlength{\tabcolsep}{5pt}%
  \renewcommand{\arraystretch}{1.13}%
}
\begin{document}

\maketitle

\lhead{Preprint}
\begingroup
\renewcommand{\thefootnote}{\fnsymbol{footnote}}
\footnotetext[1]{Corresponding author.}
\footnotetext[2]{Equal contribution. Work done during research internships at Tencent, supervised by Yeying Jin.}
\footnotetext[3]{Project Lead.}
\endgroup

\begin{figure}[htbp]
    \vspace{-1em}
    \centering
    \includegraphics[width=1\linewidth]{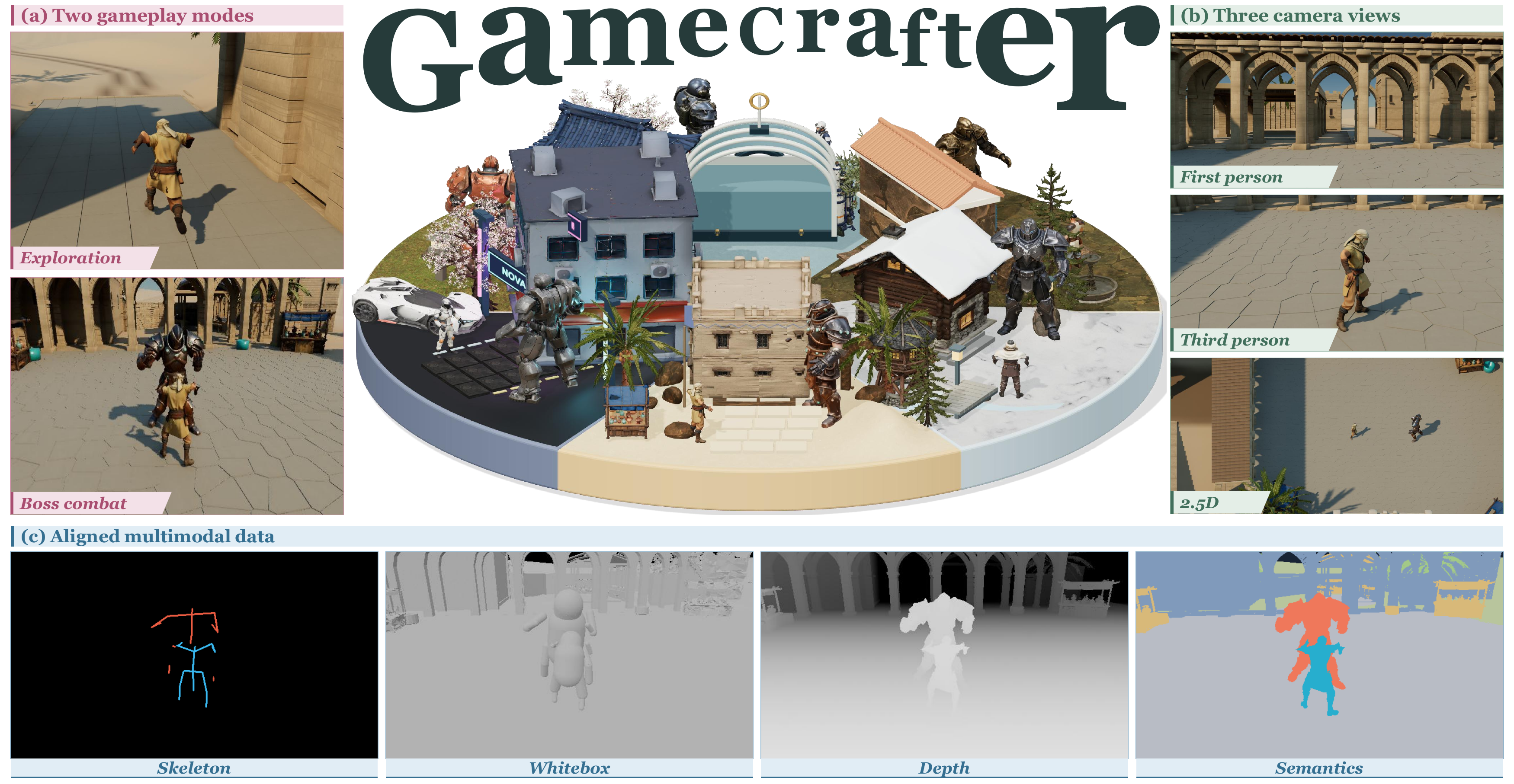}
    \vspace{-1.5em}
    \caption{
    \textbf{3D game worlds generated by GameCrafter.}
    The generated environments support
    (a) exploration and boss combat gameplay modes and
    (b) first-person, third-person, and 2.5D camera views.
    (c) Aligned RGB videos, skeleton, whitebox, depth, and semantic segmentation data
    are captured from the same simulation state and camera configuration.
    }
    \label{fig:teaser}
    \vspace{-0.5em}
\end{figure}

\begin{abstract}
Recent advances in generative models and agentic workflows make it increasingly feasible to automate game creation. Existing systems, however, mostly produce isolated assets, scenes, or games built around a single gameplay pattern, and a scene that looks right is often not playable. We present GameCrafter, an agentic framework that turns a prompt into an editable Unreal Engine world in which exploration and boss combat run in one shared runtime and can be viewed from first-person, third-person, and 2.5D cameras. GameCrafter coordinates specialist agents and tools (Tripo, Blender, and Unreal Engine) through a shared specification and an artifact dependency graph, builds environments and characters together with the executable structure they need, such as route plans, whitebox proxies, rigs, and animations, and closes the loop with visual review and automated playtests that repair only the responsible artifact. The verified worlds also yield aligned RGB, whitebox, depth, semantic, and skeleton observations. On a ten-task benchmark scored by a VLM judge, GameCrafter reaches 87.77 overall against 80.14 for the strongest baseline; core mechanics are on par, and most of the gain comes from art and presentation (73.04 vs.\ 52.81). Project Page: \href{https://teawhite.cn/GameCrafter/}{\textcolor{blue}{https://teawhite.cn/GameCrafter/}}
\end{abstract}

\input{sec_01_introduction}
\input{sec_02_related_work}
\input{sec_03_method}
\input{sec_04_experiments}
\input{sec_05_conclusion}

\subsection*{Acknowledgments}
We would like to express our sincere gratitude to Ruidong Wang and Murphy Zhao for their tremendous support throughout this project.

\bibliography{references}
\bibliographystyle{iclr2027_conference}

\clearpage
\appendix
\input{appendix}
\end{document}

%% file: sec_01_introduction.tex
\section{Introduction}

Recent advances in generative models and autonomous agents are rapidly lowering the barrier to game content creation, making it increasingly feasible to construct interactive virtual worlds from high-level user intent~\cite{dreamgarden,genie,autoue,worldclaw}. Beyond reducing the cost of game prototyping and development, scalable world generation also holds promise for applications such as embodied simulation, interactive content creation, and large-scale data generation~\cite{scenesmith,wildworld,worldrover}. However, a complete game world requires more than visually plausible assets or scenes: it must support coherent interaction and diverse gameplay within a unified, executable environment during interactive play.

Recent efforts toward automatic game creation can be broadly grouped into three directions. Visual world generation methods focus on synthesizing high-quality scenes, assets, or explorable 3D environments from text or visual inputs, but typically emphasize appearance and geometry rather than complete gameplay functionality~\cite{threedgpt,genie,gamengen,gamegenx,gamefactory,worldclaw,worldrenderer}. Code-centric and agentic game generation approaches instead generate executable game logic, yet are often developed for relatively constrained settings such as 2D or browser-based games~\cite{dreamgarden,opengame,play2code}. More recently, engine-integrated systems have begun to connect foundation models with professional game engines and content-creation software, enabling increasingly complete pipelines that combine asset preparation, scene construction, gameplay implementation, and automated testing~\cite{unrealllm,autoue}. Despite this progress, existing systems largely target a single game specification or interaction pattern, leaving the generation of high-fidelity 3D worlds that coherently support multiple gameplay modes within the same environment underexplored in existing pipelines~\cite{dreamgarden,opengame,autoue,worldclaw}.

Realizing such coherent multi-gameplay worlds is non-trivial, as it requires resolving several coupled challenges across the entire game-production pipeline. First, constructing a complete 3D game world requires coordinating heterogeneous agents and software across scene design, asset creation, gameplay logic, rendering, and testing, where errors or inconsistencies introduced at one stage can easily propagate downstream~\cite{autoue,opengame}. Second, visually plausible content is not necessarily gameplay-ready: environments must satisfy spatial constraints, while characters must support rigging, animation, collision, and interaction~\cite{scenesmith,scenecode,unrealllm}. Third, supporting multiple gameplay modes further requires these components to remain consistent within a shared runtime, while many failures can only be exposed through actual execution and playtesting~\cite{play2code,autoue}. These challenges suggest that scalable multi-gameplay generation should be formulated not as one-shot content synthesis, but as a structured, executable, and verifiable world-building process across production stages.

To address these challenges, we introduce GameCrafter, an agentic framework that generates a coherent multi-gameplay 3D game world from a single prompt. GameCrafter organizes specialized agents and heterogeneous software tools around a shared structured specification, progressively turning high-level intent into gameplay-ready assets and integrating them into a common executable runtime where multiple gameplay modes coexist consistently. By coupling structured coordination with runtime validation and iterative repair, GameCrafter transforms game generation from a collection of loosely connected production steps into a unified and verifiable world-building process.

Specifically, GameCrafter follows a four-stage pipeline that progressively transforms a high-level prompt into a verified executable world. Stage 1, \textbf{Specification-Guided Orchestration}, converts user intent into structured production requirements and coordinates specialized agents and heterogeneous software through shared intermediate artifacts. Building on this specification, Stage 2, \textbf{Structure-Aware Asset Synthesis}, constructs gameplay-ready environments, players, and bosses by jointly modeling visual appearance and executable structure, including spatial layouts, exploration routes, geometry, rigs, and animations. These assets are then assembled in Stage 3, \textbf{Multi-Gameplay World Realization}, into a shared runtime where exploration, combat, and multiple camera perspectives operate consistently within the same world. Finally, Stage 4, \textbf{Closed-Loop Quality Control}, combines visual assessment with runtime validation to detect failures, localize their causes, and iteratively repair the corresponding production stages. The resulting executable worlds further enable synchronized multi-view and multimodal data collection within the same simulation. On a ten-task benchmark scored by a VLM judge, GameCrafter matches the strongest baseline on core mechanics and improves art and presentation by about 20 points on the same benchmark tasks. By grounding gameplay and observation in a common runtime, GameCrafter connects visual world construction with the structural requirements of interaction. Scene layout, character animation, and camera configuration are treated as related parts of one executable world. The resulting environment therefore serves both as a playable experience and as a source of visual and structural observations grounded in the same underlying simulation.

To sum up, our contributions are as follows:

\begin{itemize}
    \item \textbf{Multi-gameplay game world generation.} We introduce GameCrafter, an agentic framework that builds exploration and boss combat over one shared executable world, observable from first-person, third-person, and 2.5D cameras. All modes share geometry, characters, physics, and world state instead of using a separate scene per mode, and the output is an editable Unreal Engine project rather than a video or an isolated scene.
    \item \textbf{An agentic workflow for end-to-end world creation.} We develop a framework that coordinates specialized agents and heterogeneous software across asset creation, scene construction, character rigging and animation, game-engine integration, and quality control. Through structured intermediate artifacts and closed-loop validation, the workflow turns loosely coupled generation tools into a unified and recoverable world-building process.
    \item \textbf{Synchronized multimodal game-world data.} GameCrafter produces aligned multi-view and multimodal observations directly from the generated executable worlds, including rendered RGB, structural whitebox, depth maps, and semantic representations. These observations stay aligned across gameplay modes, cameras, and modalities; measuring their value for downstream world-model training is left to future work.
\end{itemize}

%% file: sec_02_related_work.tex
\section{Related Work}
\label{sec:related_work}

\subsection{Playable 3D Game and World Generation}

Recent work has expanded language-guided content creation from individual assets to structured environments and playable games. UnrealLLM connects language agents with Unreal Engine's procedural content generation system to construct controllable and interactable scenes~\citep{unrealllm}. WorldClaw combines hierarchical planning, terrain construction, asset generation, and render-based refinement to produce large-scale worlds with editable components~\citep{worldclaw}. Game-development agents additionally coordinate simple scene construction with executable gameplay. DreamGarden uses hierarchical planning and iterative execution to develop game prototypes~\citep{dreamgarden}. AutoUE integrates asset retrieval, scene generation, gameplay and interaction code synthesis within Unreal Engine~\citep{autoue}. OpenGame targets web games through specialized coding models, reusable development skills, and execution-based evaluation~\citep{opengame}.

These systems therefore either emphasize world construction or generate executable games around a relatively fixed interaction pattern. In contrast, GameCrafter targets coherent 3D worlds in which multiple gameplay modes coexist within the same executable environment.

\subsection{Multi-Tool 3D Production agentic Workflows}

Language agents increasingly mediate access to specialized content creation software. 3D-GPT decomposes modeling tasks among specialized agents and translates language instructions into procedural operations compatible with Blender~\citep{threedgpt}. 3Dify combines retrieval-augmented generation, tool protocols, and GUI interaction to automate digital content creation tools~\citep{threedify}. Beyond tool invocation, recent systems incorporate structured coordination and feedback. SceneSmith organizes simulation-ready scene construction through hierarchical interactions among designer, critic, and orchestrator agents~\citep{scenesmith}. SceneCode represents scenes through executable asset programs and a persistent state registry for scene authoring~\citep{scenecode}.

Existing agentic systems demonstrate effective tool use and execution-based refinement, but typically optimize individual content creation tasks or bounded development workflows. GameCrafter instead coordinates heterogeneous agents and software tools across the full game-production process under shared specifications and explicit artifact dependencies between production stages.

\subsection{Data Generation for Interactive World Models}

Training world models requires data that capture how environments evolve under actions, while controllable rendering benefits from geometric and appearance information. Pairing visual observations with actions, scene structure, and temporal correspondences provides supervision beyond unannotated video. WildWorld collects action-conditioned gameplay from a commercial action role-playing game, with synchronized annotations of character skeletons, world states, camera poses, and depth~\citep{wildworld}. Generative World Renderer pairs RGB video with geometry and material G-buffers for inverse rendering and controllable visual synthesis~\citep{worldrenderer}. Magpie provides temporally aligned high-fidelity and white-box videos in Unreal Engine~\citep{magpie}.

Existing data engines provide structured observations through gameplay recording and configurable rendering. However, scaling these pipelines to diverse environments and interaction settings, or adapting their outputs to different supervision requirements, often requires additional engineering effort. GameCrafter instead integrates world and gameplay authoring with synchronized multimodal capture, enabling variation in source environments, interaction rules, camera viewpoints, and visual configurations within a unified production pipeline for playable world creation.

%% file: sec_03_method.tex
\section{Method}
\label{sec:method}

\begin{figure}
    \centering
    \includegraphics[width=1\linewidth]{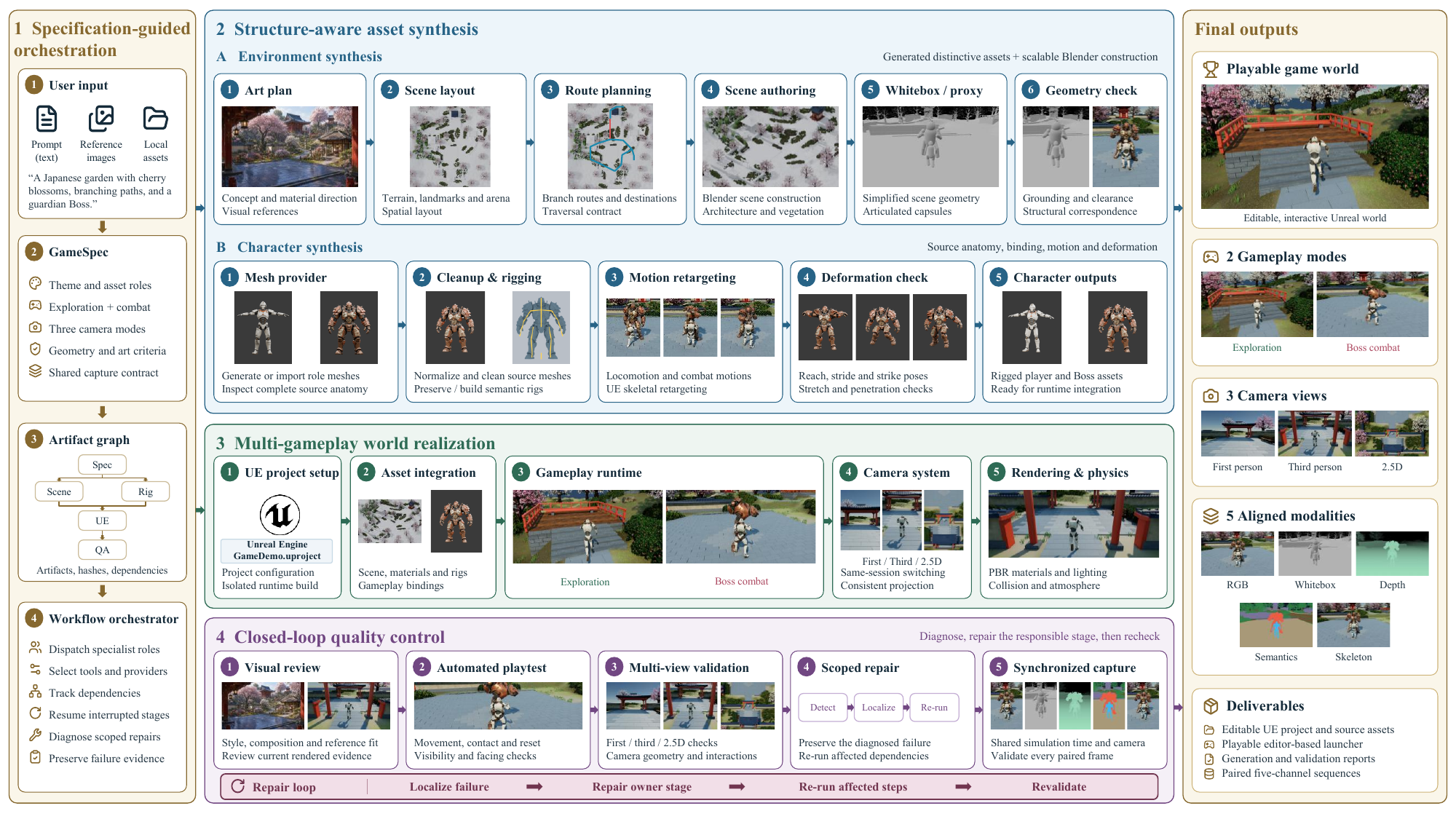}
    \vspace{-1.5em}
    \caption{
    \textbf{Overview of the GameCrafter framework.}
    (1) Specification-guided orchestration converts user inputs into a shared game specification and organizes production through an artifact dependency graph.
    (2) Structure-aware asset synthesis creates gameplay-ready environments and characters.
    (3) Multi-gameplay world realization integrates these assets into a shared Unreal Engine.
    (4) Closed-loop quality control combines visual inspection and automated playtesting to localize failures, repair responsible stages, and re-execute affected downstream steps.
    The framework produces editable, playable worlds and synchronized multimodal observations.
    }
    \label{fig:method}
    \vspace{-1em}
\end{figure}

Given a user request that may contain text prompts, reference images, and user-provided assets, GameCrafter builds an executable game world that supports multiple gameplay modes and camera views and records synchronized multimodal observations.
As shown in Figure~\ref{fig:method}, our method consists of the following four interconnected production stages:
(1) Specification-Guided Orchestration,
(2) Structure-Aware Asset Synthesis,
(3) Multi-Gameplay World Realization, and
(4) Closed-Loop Quality Control.

\subsection{Specification-Guided Orchestration}
\label{sec:spec_orchestration}

\textbf{Shared game specification.} Constructing a complete game world requires coordination across heterogeneous tasks, including environment design, character creation, animation, scene assembly, gameplay programming, rendering, and validation.
Allowing individual agents to perform these tasks independently can easily lead to inconsistent assumptions about scale, layout, asset interfaces, or gameplay requirements.
We therefore introduce \textbf{specification-guided orchestration}, which gives every stage a shared contract. A design agent converts the request into a structured game specification that fixes the visual style, environment structure, characters, gameplay requirements, camera configurations, and acceptance criteria. The specification defines not only \emph{what} to generate but also the interfaces between successive production stages throughout the workflow.

\textbf{Artifact-centric orchestration.} The creation process is represented as an artifact dependency graph whose nodes are production artifacts, such as a scene layout, a character mesh, a rigged model, an animation set, or an executable level, and whose edges are dependencies. For each task, we construct a dependency graph from its specification, which determines the artifacts to produce and their prerequisite relationships. Each specialist agent reads the specification and its prerequisite artifacts and commits a new or revised artifact, instead of exchanging free-form messages. Orchestration itself is not left to an LLM: a sequential executor resolves dependencies and dispatches each node, deterministic adapters run and validate the tools (Tripo, Blender, and Unreal Engine), and every node commits named outputs with content hashes. LLM roles plan and review artifacts (game design, asset planning, art direction, world layout, and exploration planning), and a coding agent diagnoses failures and edits new revisions. Because a configuration or source change invalidates only its dependents, completed artifacts are reused and a repair reruns only the affected nodes in the artifact dependency graph.

\subsection{Structure-Aware Asset Synthesis}
\label{sec:asset_synthesis}

A visually plausible asset is not necessarily usable in an interactive game.
An environment may appear realistic while containing disconnected paths or invalid scene geometry, while a visually appealing character may still fail under rigging, animation, or collision.
We therefore formulate asset generation as \textbf{structure-aware synthesis}: every generated asset pairs its appearance with the executable structure that gameplay needs, such as navigable geometry and collision for environments, and skeletons, skin weights, and animations for controllable players and bosses.

\textbf{Gameplay-ready environments.} For environment generation, GameCrafter first derives an art plan from the specification, including visual references, material families, and reusable scene assets.
In parallel, a layout agent constructs the metric structure of the world, including terrain organization, landmarks, boss arenas, and spatial connectivity.
An exploration planner further determines traversable routes, branching paths, destinations, and transitions between gameplay regions.
These constraints guide scene construction in a 3D content-creation environment, where terrain, roads, architecture, and decorative assets are assembled into a coherent playable scene.

In addition to the rendered environment, we construct a structural proxy representation that preserves gameplay-relevant geometry while removing unnecessary visual detail.
This representation captures navigable surfaces, openings, collision-relevant objects, and spatial boundaries, providing a bridge between visual scene synthesis and downstream runtime integration within the game engine. The proxy also separates the spatial requirements of gameplay from the visual complexity of the rendered scene. Detailed materials and decorative geometry contribute to appearance, while navigable surfaces, openings, and boundaries determine how a player can move through the environment. Keeping these properties explicitly represented allows scene construction and runtime integration to refer to a common spatial structure when checking whether the generated environment supports the intended activities.

\textbf{Animation-ready characters.} Player and boss meshes are generated or retrieved independently, followed by geometry normalization, mesh cleanup, skeleton construction or adaptation, skinning, and animation retargeting.
We validate each character under a set of representative poses and motions to identify common deformation failures such as incorrect joint behavior, mesh adhesion, or missing skinning weights.
The resulting character package therefore contains not only appearance assets, but also the kinematic structure required for runtime animation and interaction.

\subsection{Multi-Gameplay World Realization}
\label{sec:world_realization}

The synthesized assets must ultimately be grounded into a common executable environment.
We therefore introduce \textbf{multi-gameplay world realization}, which integrates heterogeneous assets into a shared runtime rather than creating independent scenes for individual gameplay demonstrations in separate executable environments.

\textbf{Unified runtime.} An executable world combines scene geometry and environment assets, characters and animations, gameplay and interaction logic, and camera and rendering configurations within one executable project.

In our implementation, these components are assembled inside a commercial game engine.
Scene geometry, materials, collision, characters, skeletons, and animations are first imported into a unified world coordinate system.
Runtime logic then instantiates movement, interaction, combat, damage, death, reset, and other relevant gameplay behaviors.
Environment rendering further integrates lighting, physically based materials, atmospheric effects, and engine-level rendering features to preserve the original visual quality of the generated 3D assets in the playable environment.

\textbf{Multiple gameplay modes.} Gameplay modes such as exploration and boss combat run over the \emph{same} persistent world rather than separate worlds built for each mode, so geometry, characters, spatial coordinates, physics, and world state stay consistent when the player moves from exploration into combat within the same level.

\textbf{Multiple camera views.} The same world can be observed from first-person, third-person, and orthographic 2.5D cameras without duplicating or regenerating it.

\subsection{Closed-Loop Quality Control}
\label{sec:quality_control}

Game-world generation contains failure modes that cannot be detected reliably from static assets alone.
For example, a character may appear correct in a neutral pose but deform incorrectly during combat, while a scene may look visually complete yet contain blocked paths, invalid collision, or inconsistent camera behavior.
GameCrafter therefore incorporates a \textbf{closed-loop quality control} process that validates both visual quality and executable behavior.

\textbf{Visual and runtime validation.} We collect two kinds of evidence: visual evidence, such as rendered views, character poses, and appearance comparisons, and runtime evidence from actual execution, such as automated playtests, camera checks, geometric validation, and gameplay-state measurements collected during runtime execution.

Visual review agents evaluate properties that are difficult to express through deterministic rules, such as style consistency, scene composition, character appearance, and visible deformation artifacts.
Executable checks complement them by testing properties such as route connectivity, collision validity, animation continuity, combat interaction, death and reset behavior, and camera consistency.
A world is accepted only when all required quality gates are satisfied for both visual content and runtime behavior.

\textbf{Targeted repair.} When a check fails, the failure is assigned to the artifact that owns the violated property; for example, a blocked route is owned by layout, support, and collision, and stretched armor by landmarks and skin weights (Appendix~\ref{app:repair}). The coding agent diagnoses the cause, edits a new revision of that artifact, and reruns only its dependents instead of restarting the pipeline. Hard checks remain mandatory, while optional polish stops once a generated world is accepted.

\textbf{Synchronized data capture.} Once a world passes validation, the same runtime is used for capture: for each world state and camera, GameCrafter records RGB, whitebox, depth, semantic, and skeleton observations that share the same simulation state and camera configuration. Repeating this across gameplay modes and viewpoints yields an aligned multi-view, multimodal dataset. These modalities describe complementary aspects of the same executable environment: RGB captures rendered appearance, whitebox and depth expose spatial structure, and semantic and skeleton observations describe scene categories and character configuration. Their shared state and camera configuration connect visible content to the corresponding structural representations. Consequently, capture is integrated with the world-building process, so the environment used to demonstrate gameplay also serves as the source of its paired multimodal observations.

%% file: sec_04_experiments.tex
\providecommand{\expTBD}[1]{\textbf{[TBD: #1]}}

\section{Experiments}
\label{sec:experiments}

We evaluate \textbf{GameCrafter} from two complementary perspectives, reflecting its dual role in both playable game creation and synchronized multimodal data production:
\begin{itemize}
    \item \textbf{Q1: Scene Quality.} How well does GameCrafter generate visually coherent, spatially structured, and prompt-aligned 3D scenes and characters for use as both playable game content and sources of aligned multimodal data?
    \item \textbf{Q2: Playability.} Can GameCrafter integrate the generated content into playable games that satisfy the specified gameplay requirements, execute mechanics correctly, and provide clear feedback during both exploration and boss combat throughout the shared executable environment?
\end{itemize}
\subsection{Experimental Setup}

\subsubsection{Benchmark}

We construct a benchmark of ten tasks, each combining a shared gameplay specification with a scene-specific description. All tasks require a controllable humanoid player, a humanoid melee boss, connected exploration and combat spaces. The scene descriptions vary architectural styles, route topology, elevation, materials, illumination, and character appearance. The tasks are grouped into two easy, three medium, three hard, and two very hard cases according to the complexity of their scene and route designs.

\subsubsection{Settings}

\begin{figure}[t]
    \centering
    \includegraphics[width=0.95\linewidth]{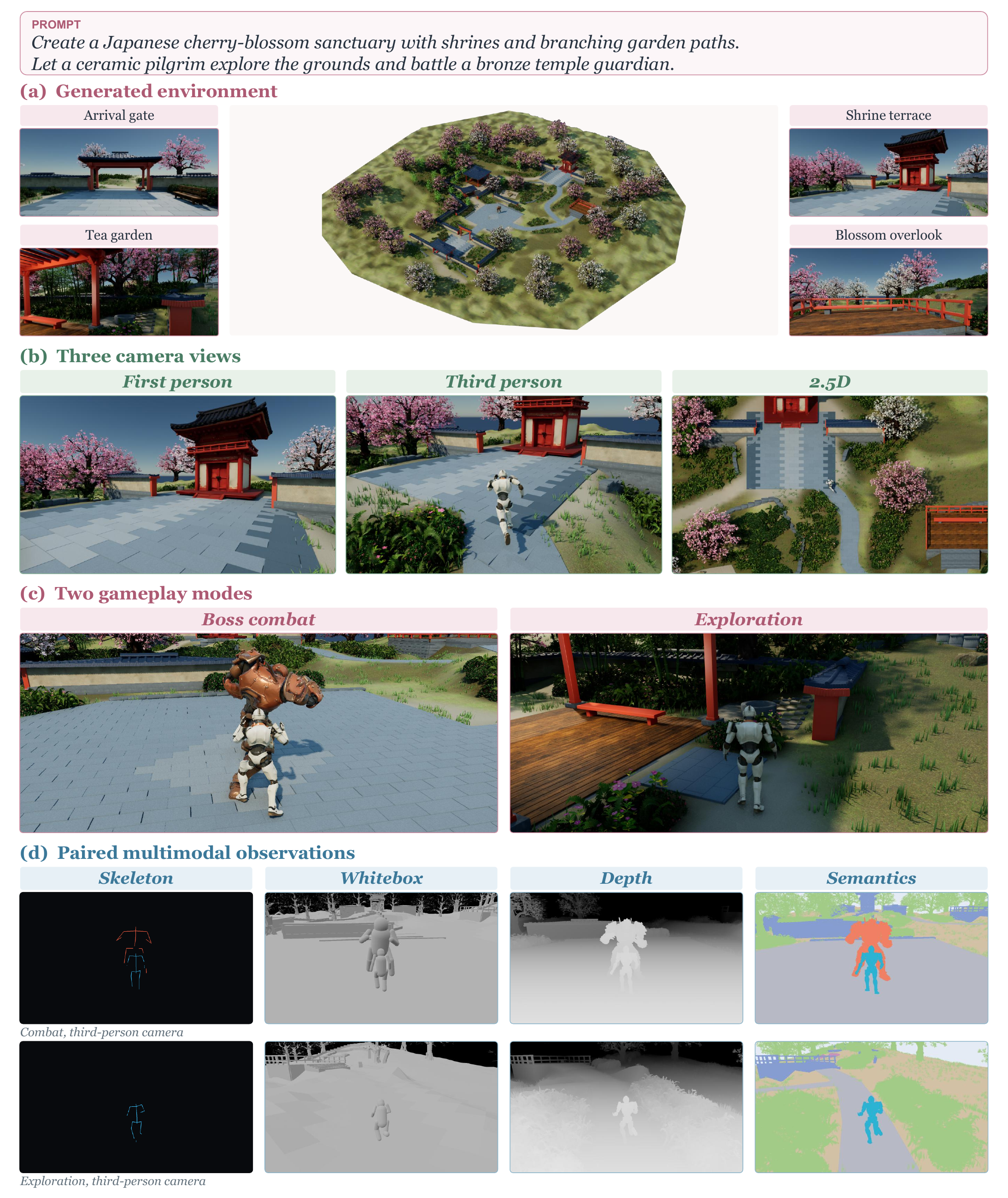}
    \vspace{-1em}
    \caption{
    \textbf{A Japanese cherry-blossom sanctuary generated by GameCrafter
    from the prompt shown above.}
    (a) Environment overview and representative locations.
    (b) First-person, third-person, and 2.5D camera views.
    (c) Boss combat and exploration within the generated world.
    (d) Paired skeleton, whitebox, depth, and semantic observations
    for combat (top row) and exploration (bottom row),
    captured from the corresponding third-person views, with each modality depicting the same world state and camera configuration.
    }
    \label{fig:generated_example}
    \vspace{-1em}
\end{figure}

\paragraph{Baselines.}
We compare GameCrafter with three baselines. AutoUE~\citep{autoue} automates Unreal Engine game development through asset retrieval, scene generation, gameplay code synthesis, and automated playtesting. Codex with 3AGameFactory~\citep{gamefactory3a} augments the coding agent with specialized game-development tools and workflows; we use its UE5 workflow for scene assembly and gameplay implementation. Standalone Codex uses its general-purpose coding and tool-use capabilities to build games without a dedicated game-production workflow.

\paragraph{Evaluation Protocol and Implementation.}
We adopt a VLM-based evaluation protocol to assess scene quality and playability. All baselines and GameCrafter use gpt-6-astra with high reasoning effort for generation. Evaluation is also conducted by Codex using the same model and reasoning configuration. For each generated game, the evaluator receives the task specification and a fixed evaluation prompt containing the playtesting procedure and scoring rubrics. Scores are grounded in visual observations and interaction outcomes, with supporting screenshots and brief explanations. All methods follow the same evaluation procedure and playtesting budget. Each evaluation takes place in a fresh session without access to generation history or previous scores, and evaluation feedback is not returned to the generation process. All four dimensions are scored by this judge from playtest evidence (screenshots, clips, and input logs); none is computed programmatically. The judge sees neither the method identity nor the difficulty label, and every game receives the same six-minute playtest budget. Because the judge shares the model family used for generation and its art anchors have not been calibrated against human ratings, we read the A scores as indicative.

\paragraph{Metrics.}
We adapt the four-dimensional evaluation framework of GameCraft-Bench~\citep{gamecraftbench} to our 3D benchmark. \emph{Core Mechanics} (M) evaluates whether the requested gameplay loop functions correctly, including player movement, melee combat, dodging, hit reactions, and encounter reset. \emph{Content Depth} (D) measures the realization of the requested playable content, including distinct areas, route structures, exploration coverage, and scene elements. \emph{Functional Visuals} (V) assesses the readability of gameplay information, including action feedback, character visibility, and navigation cues. \emph{Art and Presentation} (A) evaluates the visual coherence and quality of both characters and environments, including architectural style, materials, lighting, and the visual design of player and boss characters.

We evaluate each game using fixed, task-specific rubrics grounded in observed gameplay evidence. The rubric comprises 18 items: six for M and four each for D, V, and A. Each item is further decomposed into atomic checks, with task-specific requirements determining the applicable content and spatial checks. M/D/V checks use scores of $0$, $0.5$, and $1$ for no, partial, and clear demonstrated fulfillment, respectively. A checks use quality ratings from $0$ to $4$, normalized to $[0,1]$. The five levels correspond to clear failure (0), rough (1), competent (2), excellent (3), and outstanding (4). Unobserved checks contribute zero and remain in the denominator. We average check scores within each item, then item scores within each dimension, and rescale to 0--100. The overall score combines these four dimensions as
\begin{equation}
    \mathrm{Overall}
    = 0.15\,\mathrm{M}
    + 0.35\,\mathrm{D}
    + 0.15\,\mathrm{V}
    + 0.35\,\mathrm{A}.
\end{equation}
We first average scores across runs within each task and then equally across the ten tasks.

\begin{figure}
    \centering
    \includegraphics[width=\linewidth]{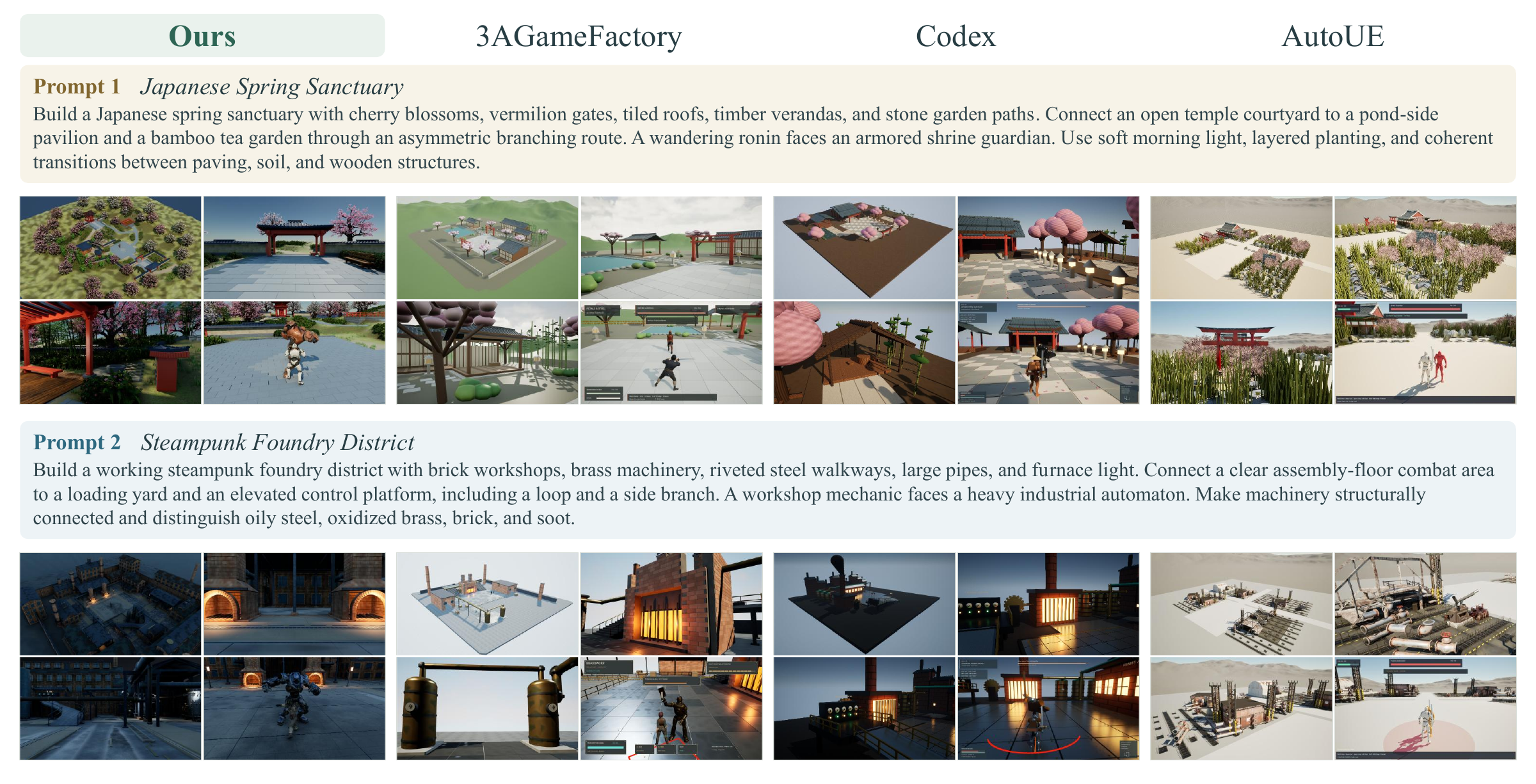}
    \caption{
    \textbf{Qualitative comparison on two benchmark tasks.}
    GameCrafter is compared with 3AGameFactory, Codex, and AutoUE
    using the same prompt for each task:
    \emph{Japanese Spring Sanctuary} (top) and
    \emph{Steampunk Foundry District} (bottom).
    }
    \label{fig:qualitative_comparison}
\end{figure}

\begin{table}[t]
\centering
\caption{
Quantitative comparison on the ten-task 3D game-generation benchmark.
All scores are reported on a 0--100 scale; higher is better for all four dimensions and the overall score.
}
\label{tab:game_comparison}
\footnotesize
\renewcommand{\arraystretch}{1.1}
\setlength{\tabcolsep}{16pt}

\begin{tabularx}{\linewidth}{
@{}
>{\raggedright\arraybackslash}X
ccccc
@{}
}
\toprule
Method
& M $\uparrow$
& D $\uparrow$
& V $\uparrow$
& A $\uparrow$
& Overall $\uparrow$ \\
\midrule

AutoUE
& 79.58 & 37.48 & 55.21 & 43.75 & 48.65 \\

Codex
& 98.33 & 92.03 & 83.75 & 49.22 & 76.75 \\

Codex + 3AGameFactory
& \textbf{100} & 92.51 & 95.21 & 52.81 & 80.14 \\

\midrule
\textbf{Codex + GameCrafter (Ours)}
& \textbf{100} & \textbf{93.37} & \textbf{96.86} & \textbf{73.04} & \textbf{87.77} \\

\bottomrule
\end{tabularx}

\end{table}

\subsection{Qualitative Results}

As shown in Figure~\ref{fig:qualitative_comparison}, we compare GameCrafter with the baseline methods on benchmark tasks 05 and 07. GameCrafter produces detailed, visually coherent environments alongside high-quality character models and animations. In comparison, 3AGameFactory and Codex produce coarse, low-polygon environments with limited detail, while AutoUE uses detailed assets but arranges them with poor spatial coherence. Gameplay observations further reveal character deformation and animation artifacts in 3AGameFactory, whereas Codex and AutoUE exhibit overly simplistic character models and animations, limiting their overall visual polish in these examples.

\subsection{Quantitative Results}
Table~\ref{tab:game_comparison} shows that Codex + GameCrafter achieves the highest overall score of \textbf{87.77} on the ten-task benchmark, improving upon standalone Codex by \textbf{11.02} points and Codex + 3AGameFactory by \textbf{7.63} points. Compared with Codex + 3AGameFactory, both methods reach \textbf{100.00} in Core Mechanics, while GameCrafter yields modest gains in Content Depth (\textbf{+0.86}) and Functional Visuals (\textbf{+1.65}). The largest difference is in Art and Presentation, where the score increases from \textbf{52.81} to \textbf{73.04}. Under the benchmark's weighting, this dimension accounts for approximately \textbf{7.08} points of the overall improvement. These results suggest that GameCrafter's main contribution is stronger visual presentation and quality, accompanied by comparable gameplay functionality and slightly better content coverage and gameplay readability on the evaluated tasks. The per-dimension results help clarify the scope of this improvement. Matching Core Mechanics scores indicate comparable fulfillment of the evaluated gameplay requirements, while the differences in Art and Presentation concern the visual realization of those requirements. The qualitative examples complement the scores by showing scene organization, asset detail, and character appearance.

%% file: sec_05_conclusion.tex
\section{Conclusion}
We presented GameCrafter, an agentic framework that combines structured production with execution-guided repair to generate playable, editable 3D worlds in which exploration, boss combat, and three camera views share one runtime and yield synchronized multimodal observations. On our benchmark, it matches the strongest baseline on core mechanics and improves art and presentation.

\textbf{Limitations.} Our evaluation covers one gameplay configuration, a humanoid player who explores a level and fights one melee boss, with a six-minute playtest per game; longer games with multiple levels or narrative progression remain untested. Scores come from a VLM judge of the same model family as the generator on ten tasks, and its art anchors are not yet calibrated against human ratings. We have also not measured the benefit of the captured data for downstream world-model training. Extending GameCrafter to more mechanics, calibrating the judge with human players, and validating the data are the main next steps.

%% file: appendix.tex
\begingroup
\gcappendixsetup
\section{End-to-End World Generation}
\label{app:overview}\label{app:workflow}
GameCrafter turns a prompt and optional reference images into an editable Unreal Engine (UE) world with exploration, Boss combat, three camera modes, and paired observations. Design, production, and review share versioned specifications, assets, an executable project, and evidence. Each handoff commits an artifact; each repair revises its responsible source and rechecks affected consumers.

\begin{figure}[H]\centering
\includegraphics[width=\linewidth,height=0.35\textheight,keepaspectratio]{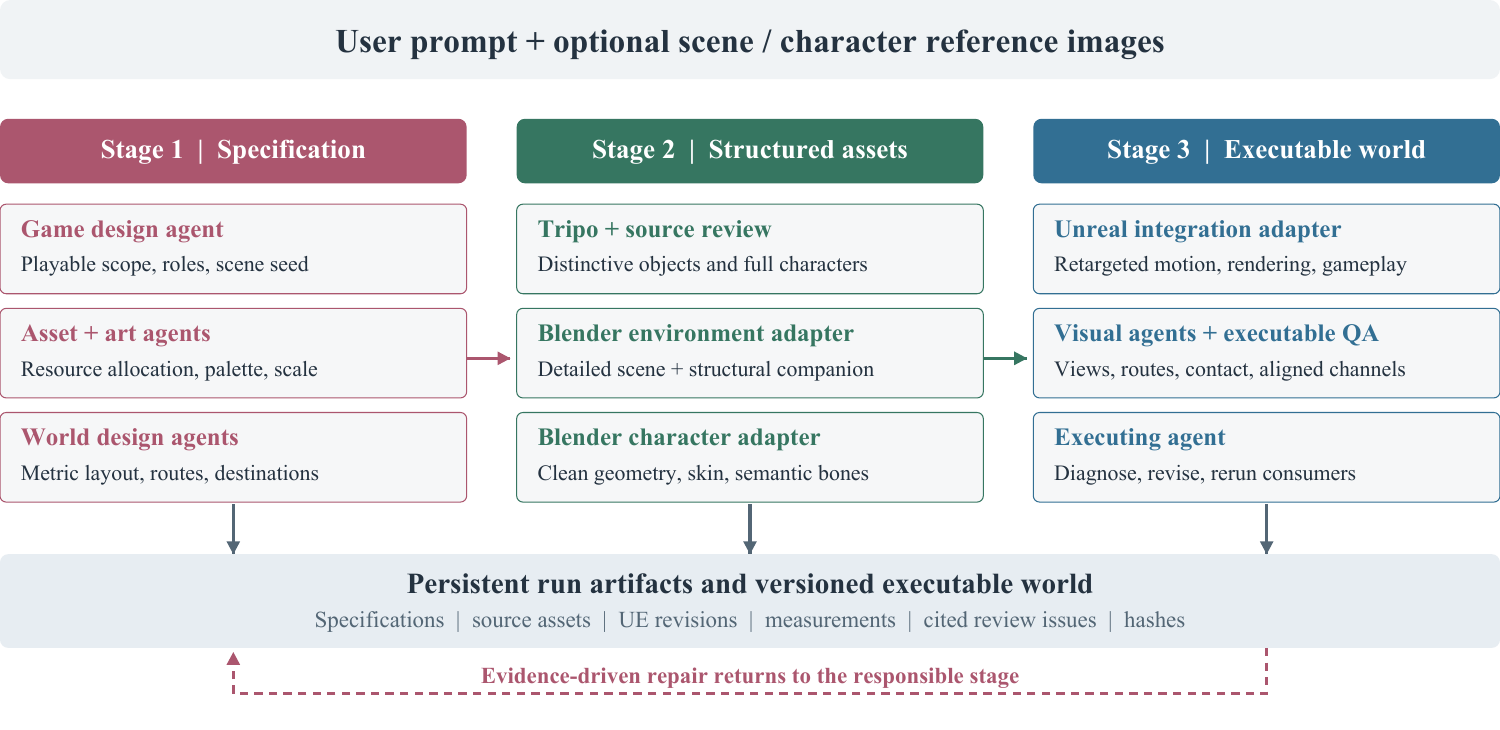}
\caption{\textbf{Artifact-mediated coordination.} Roles share specifications and source-linked evidence. Arrows denote handoffs and repair dependencies; they do not imply simultaneous agent execution. Stages~1--3 in the figure correspond to Sections~\ref{sec:spec_orchestration}--\ref{sec:world_realization}; the review and repair paths implement Closed-Loop Quality Control (Section~\ref{sec:quality_control}).}\label{fig:app-orchestration}\end{figure}

\gcpara{Roles and tools.}
Model roles plan or review; deterministic adapters validate and execute; the coding agent diagnoses and repairs. Tripo supplies source geometry, Blender prepares assets and constructs the scene, and UE realizes motion, rendering, collision, gameplay, and capture. Art and layout planning consume resources that actually arrived, so specification and production interleave.

\gcpara{Execution scope.}
The executor is sequential, while independent remote environment requests may overlap. The sections below follow specification, structured construction, and executable-world validation within its finer dependency graph. Case-specific inputs and settings are stated in each case figure.

\subsection{Stage 1: Specification-Guided Orchestration}
\label{app:stage1}\label{app:contracts}
\begin{table}[H]\centering\small
\caption{Planning roles and their committed decisions.}\label{tab:app-roles}
\begin{tabularx}{\linewidth}{P{1.03in}YY}\toprule
Role & Input & Output \\\midrule
Game design & Brief, references, supported schema & World identity, character roles, gameplay, concept prompt \\
Asset planning & Design, concept, resource menu, budget & Generated objects versus authored construction; scale and source criteria \\
Art direction & Concept, prepared sources, observed albedo & Resource-grounded palette, material roles, regional identity \\
World layout & Design, art plan, geometry grammar & Metric terrain, buildings, encounter core, spawns \\
Exploration planning & Current scene, destinations, constraints & Branches, widths, elevations, itinerary and return \\\bottomrule
\end{tabularx}
\end{table}

\gcpage
\subsubsection{Visual References and Production Specifications}
\label{app:concepts}
The design agent specifies architecture, palette, lighting, an encounter space, and traversal destinations. Its concept prompt goes to \gc{gpt-image-2}: generation for text input, editing for a scene reference. The image guides appearance and spatial organization; metric layout is committed separately. The complete prompts are provided in the supplementary material.

\begin{figure}[H]\centering
\includegraphics[width=\linewidth,height=0.27\textheight,keepaspectratio]{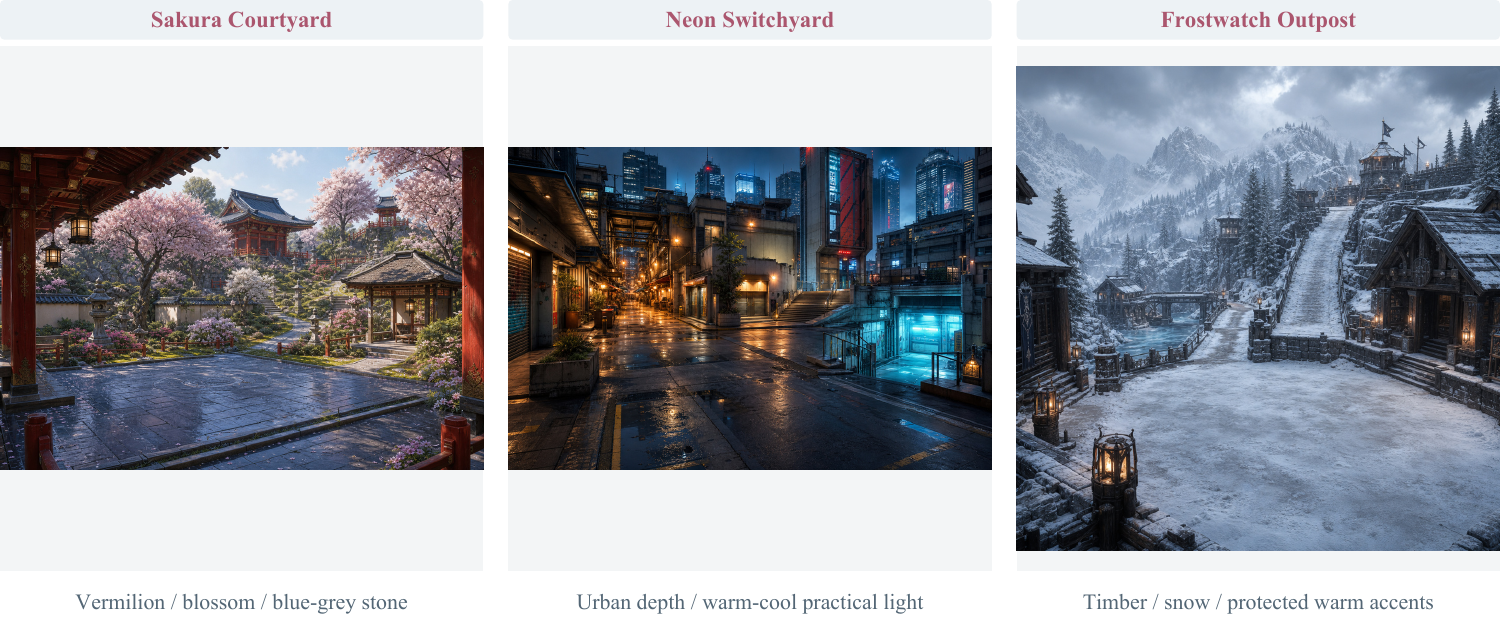}
\caption{\textbf{Actual concept outputs.} Sakura, Neon, and Frostwatch references establish distinct architectural, material, and spatial targets for downstream production.}\label{fig:app-concepts}\end{figure}

\subsection{Stage 2: Structure-Aware Asset Synthesis}
\label{app:stage2}
\subsubsection{Environment Assets and Material Preparation}
\label{app:environment}
Tripo generates distinctive buildings, plants, and equipment from text or images. Blender authors scalable and traversable structures. The adapter persists task IDs, polls, downloads, then prepares bounds, scale, UVs, materials, and structural proxies. Source review checks completeness, useful gaps, and unwanted bases; matched PBR maps retain provenance. Generated buildings serve as exterior landmarks unless access is explicitly authored and tested.

\begin{figure}[H]\centering
\includegraphics[width=\linewidth,height=0.38\textheight,keepaspectratio]{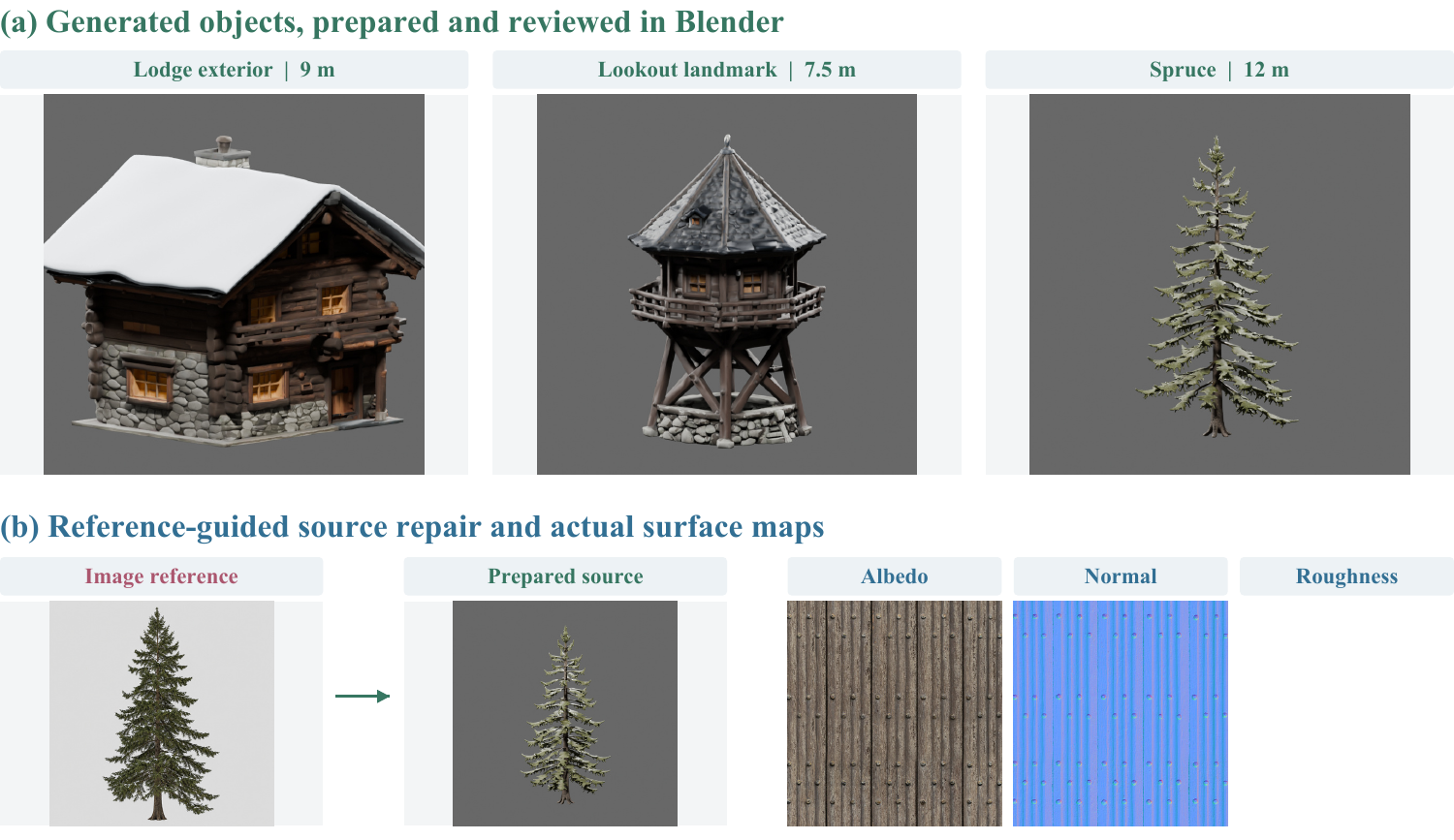}
\caption{\textbf{Frostwatch source assets.} Prepared lodge, lookout, and spruce; an image-guided spruce revision; and matched wood PBR maps. Blender inspection renders are distinct from final UE imagery.}\label{fig:app-env-sources}\end{figure}

\gcpage
\subsubsection{Map Layout, Exploration Routes, and Structural Whitebox}
\label{app:map}
\begin{figure}[H]\centering
\includegraphics[width=\linewidth,height=0.46\textheight,keepaspectratio]{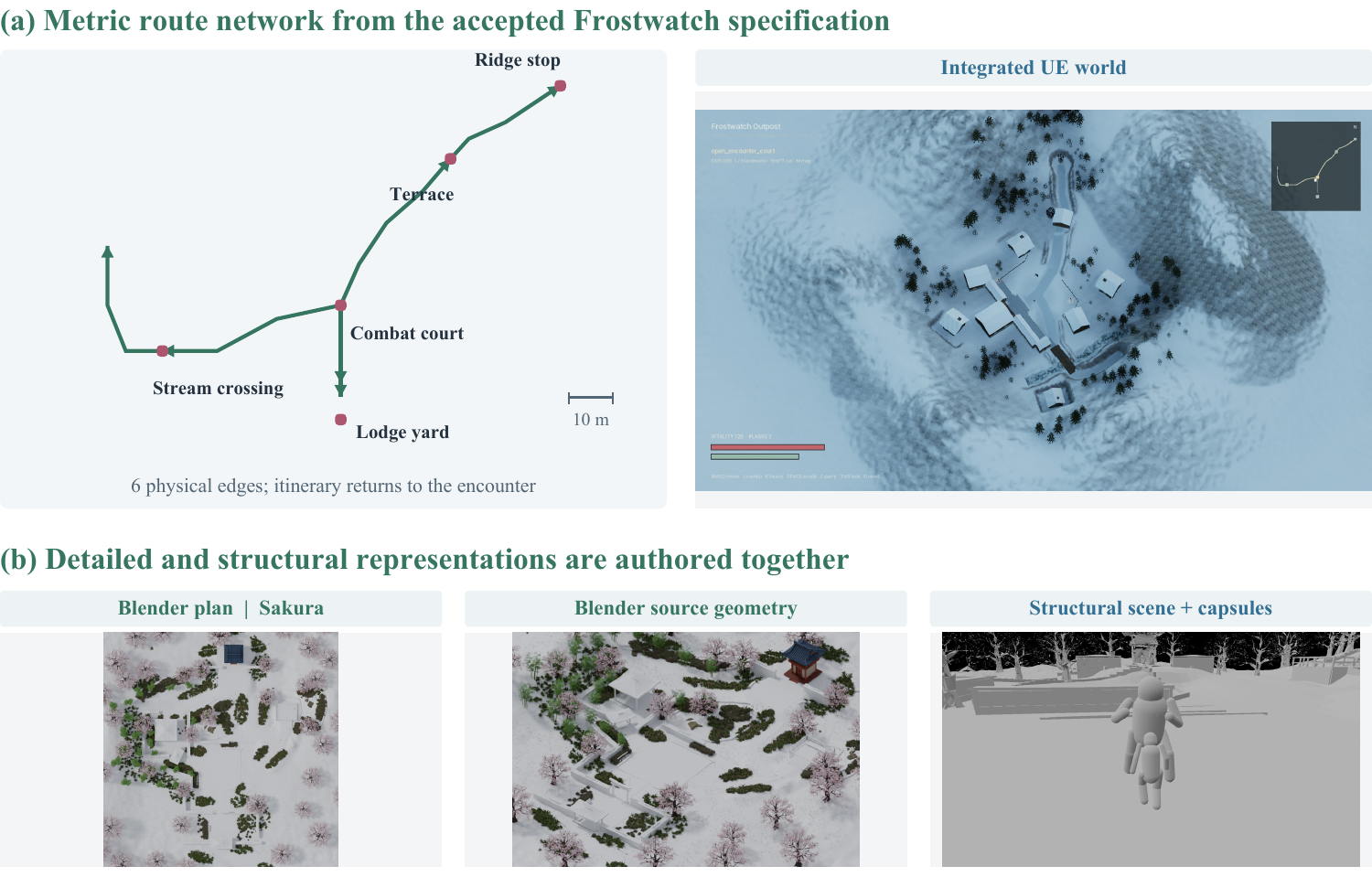}
\caption{\textbf{Spatial design and geometric realization.} Frostwatch's authored route coordinates and UE overview; Sakura's Blender plan/oblique views and native whitebox. The route diagram is a specification, not a player trace.}\label{fig:app-map}\end{figure}

\gcpara{A metric, playable layout.}
Routes carry control points, widths, elevations, surface ownership, and an ordered itinerary. Frostwatch contains six physical edges connecting five destinations: encounter court, lodge workyard, stream crossing, observation terrace, and ridge signal stop. The itinerary visits branches and returns to combat. Destinations vary in function, enclosure, elevation, and silhouette; props and vegetation remain outside route clearances.

\begin{table}[H]\centering\small
\caption{Spatial contracts become construction and runtime checks.}\label{tab:app-contracts}
\begin{tabularx}{\linewidth}{P{1.2in}YY}\toprule
Contract & Blender realization & Acceptance evidence \\\midrule
Terrain and routes & Fitted paving, foundations, ramps, stairs & Saved support geometry and collision-enabled UE traversal \\
Destinations & Distinct masses, openings, regional materials & Arrival views, clearance, route continuity \\
Source placement & Metric scale, transforms, planting regions & Bounds, corridor exclusion, camera visibility \\
Structural companion & Terrain, major masses, floors, openings & Shared transforms and camera; bounded geometric error \\\bottomrule
\end{tabularx}
\end{table}

\gcpara{Whitebox is built alongside detail.}
Blender produces simplified terrain and architecture; generated sources contribute structural proxies. Articulated capsules follow evaluated character bones. These share camera and time with RGB, while being excluded from normal-play collision, shadows, and indirect lighting. The current terrain contract bounds its 95th-percentile height error to 18\,cm; simplified silhouettes need not match detailed RGB boundaries.

\gcpage
\subsubsection{Character Cleanup, Rigging, and Skinning}
\label{app:characters}
\begin{figure}[H]\centering
\includegraphics[width=\linewidth,height=0.47\textheight,keepaspectratio]{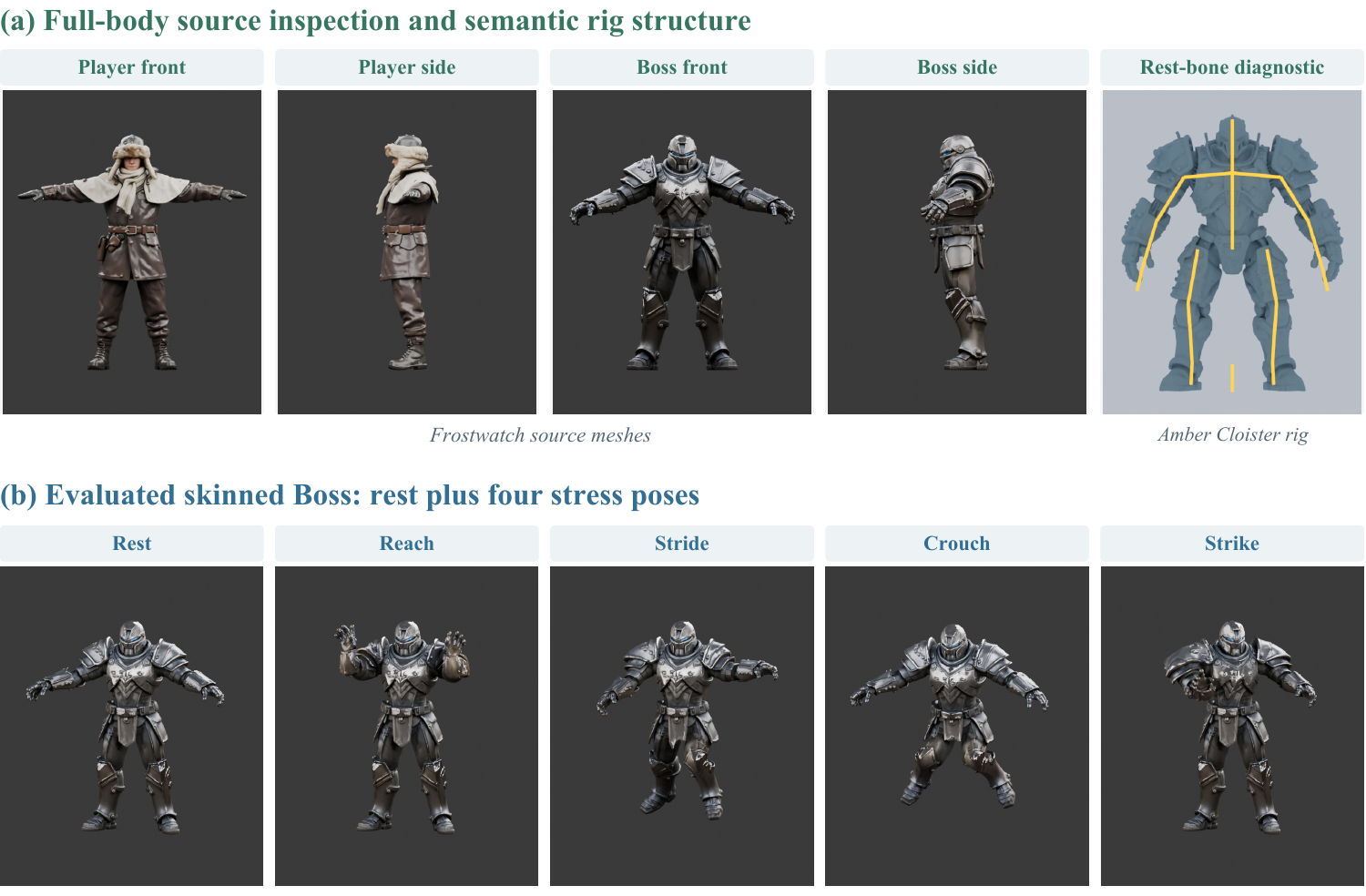}
\caption{\textbf{Source and skin checks.} Frostwatch player/Boss inspections; Amber Cloister rest-bone diagnostic; and Frostwatch Boss deformations in rest, reach, stride, crouch, and strike poses.}\label{fig:app-characters}\end{figure}

\gcpara{Inspect, clean, bind.}
Character prompts request a complete unarmed figure with visible feet and separated limbs. Source review checks anatomy, landmarks, and forward direction. Blender conservatively welds near-coincident vertices and removes degeneracies or tiny flecks while preserving UV seams and anatomical gaps. Usable existing rigs are retained. Otherwise, source-aware landmarks place a humanoid armature; anatomical-chain weighting or bone heat creates real vertex weights and an armature modifier, with rigid-region overrides where needed.

\gcpara{Verify deformation.}
Rest plus four moving poses test edge stretch, spikes, displacement, and silhouette. Missing limbs or fused anatomy require source repair; bad weights require rebinding. UE rechecks deformation under retargeted motion.

\begin{figure}[H]\centering
\includegraphics[width=\linewidth,height=0.23\textheight,keepaspectratio]{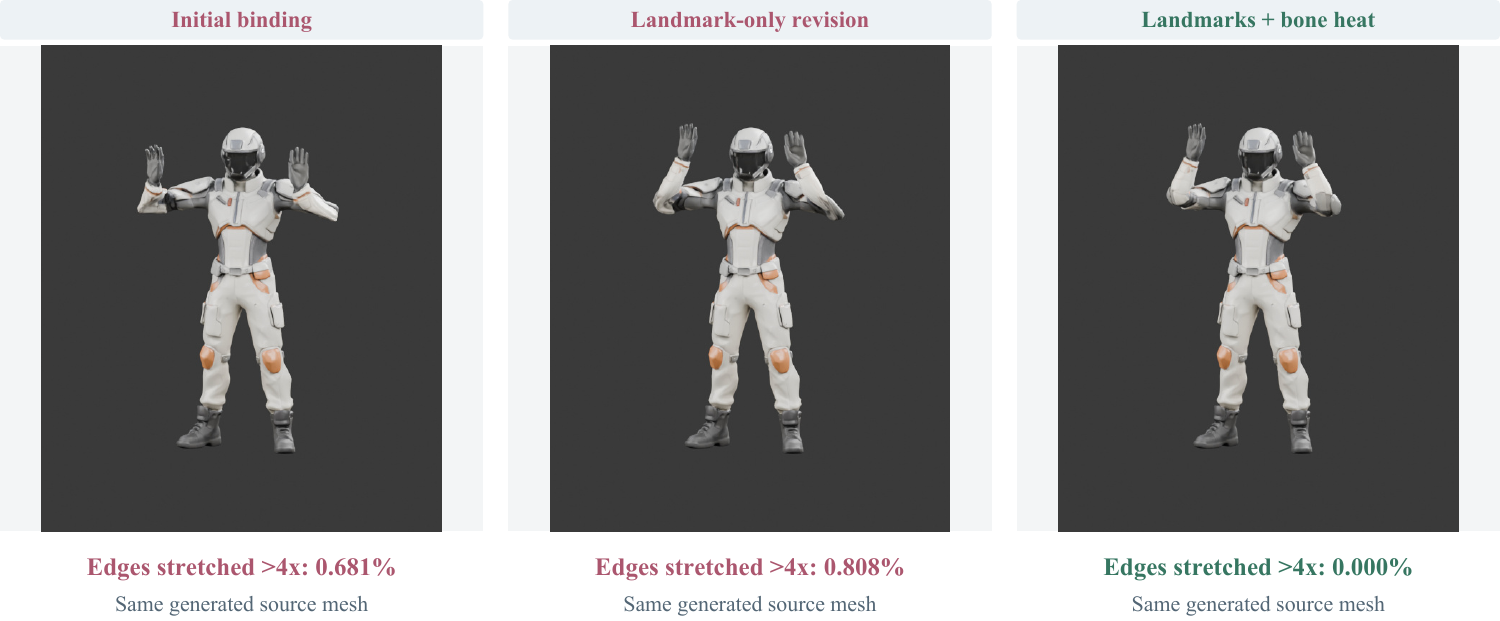}
\caption{\textbf{Neon skinning repair on one unchanged mesh.} Reach-pose edges stretched beyond $4\times$: 0.6809\% initially, 0.8082\% after landmark-only repair, and 0\% with source-aware landmarks plus bone heat. These measurements illustrate a single repair and are not a controlled ablation.}\label{fig:app-skin-repair}\end{figure}

\gcpage
\subsection{Stages 3--4: Multi-Gameplay World Realization and Closed-Loop Quality Control}
\label{app:stage3}
\subsubsection{UE Integration, Animation, and Gameplay}
\label{app:runtime}\label{app:animation}
\gcpara{Assemble one shared runtime.}
UE imports scene geometry, materials, skins, and bone mappings; configures lighting and collision; and connects exploration and a single humanoid melee Boss encounter. Health, contact, hit reactions, death, reset, and physical return from exploration are checked in the same world. Delivery includes an editable project and editor launcher.

\gcpara{Retarget motion.}
Semantic IK chains map installed UE motions onto each character. The 14 required slots cover idle, four walk directions, jog, three light attacks, charged attack, dash, two hit reactions, and death. The implementation retargets this declared motion dependency rather than invoking a trained motion-generation service.

\begin{figure}[H]\centering
\includegraphics[width=\linewidth,height=0.18\textheight,keepaspectratio]{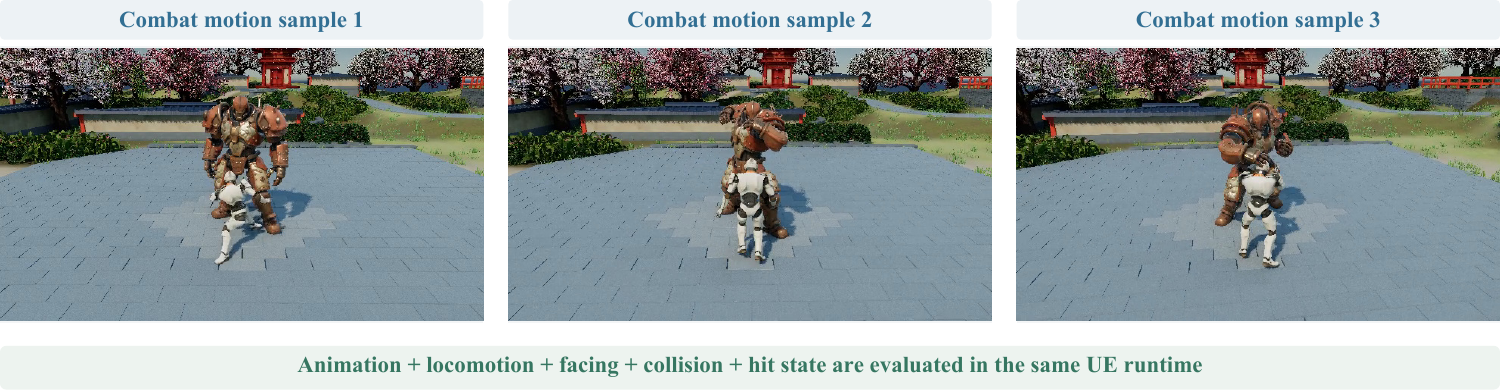}
\caption{\textbf{Integrated animation.} Recorded Sakura combat poses show full-body motion; contact, health changes, and timing are verified separately in the runtime.}\label{fig:app-motion}\end{figure}

\begin{table}[H]\centering\small
\caption{Runtime acceptance across gameplay and cameras.}\label{tab:app-runtime-checks}
\begin{tabularx}{\linewidth}{P{1.1in}Y}\toprule
Condition & Required evidence \\\midrule
Exploration & Complete collision-enabled itinerary, destination coverage, physical Boss return \\
Combat & Consistent trajectories, attack contact, health/reactions, reset, visible hit frames \\
Facing & Travel and evaluated anatomy agree; a valid injected $90^\circ$ error is rejected \\
Camera switching & Startup and first--third--isometric--third sequence; correct projection and restored visibility \\
Capture / performance & Active openings in all requested jobs; normal-play frame times measured separately \\\bottomrule
\end{tabularx}
\end{table}

\gcpara{Camera switching and gameplay validation.}
First-person, third-person, and 2.5D modes switch within one session. The player body is hidden in first person and visible again in other modes. Neon's isometric dark bands were localized to short-range ambient occlusion; a projection-specific fix also had to run during startup, not only camera switching. This motivates checking initialization, transitions, and moving anatomy in the integrated project.

\gcpage
\subsubsection{Visual Review, Targeted Repair, and Recovery}
\label{app:repair}\label{app:execution}
\begin{figure}[H]\centering
\includegraphics[width=\linewidth,height=0.22\textheight,keepaspectratio]{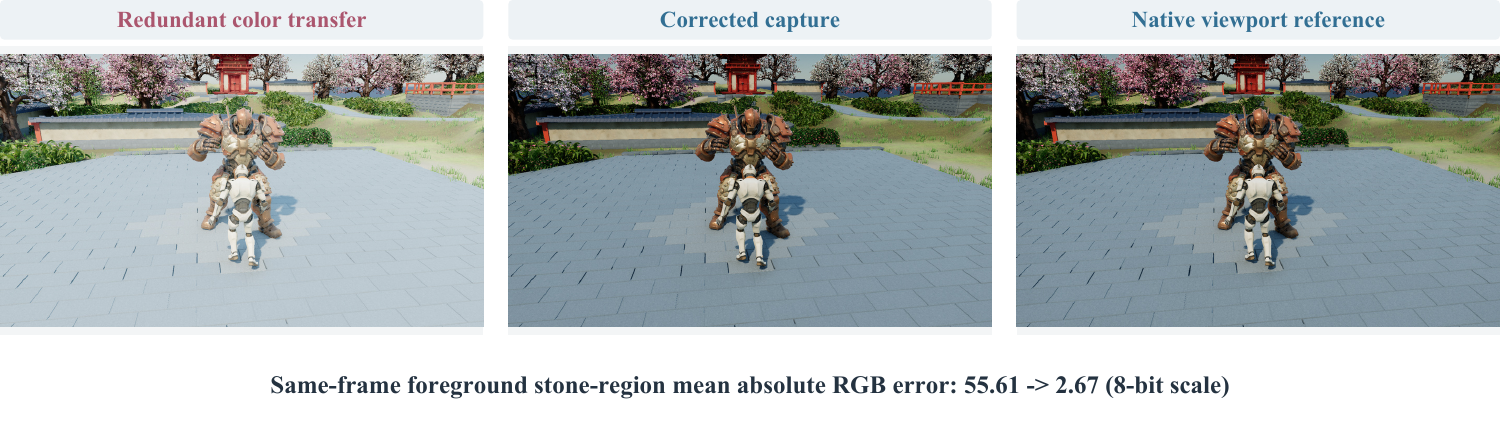}
\caption{\textbf{Sakura RGB-transfer repair.} Removing a redundant transfer reduced mean absolute 8-bit RGB error from 55.61 to 2.67 in a foreground stone region against the native reference, without changing scene lighting.}\label{fig:app-capture-repair}\end{figure}

\gcpara{Review source-linked evidence.}
The reviewer compares current normal-rendered overviews, routes, and destinations with the brief, concept, and executable checks. Each issue records severity, cited evidence, defect, repair, and verification. Targeted geometry or rendering diagnostics distinguish ambiguous causes before reconstruction.

\begin{table}[H]\centering\small
\caption{Repair the layer responsible for the observed failure.}\label{tab:app-repair-owners}
\begin{tabularx}{\linewidth}{P{1.18in}YY}\toprule
Failure & Owner & Recheck \\\midrule
Fused / missing anatomy & Source geometry & Completeness, deformation, retargeting \\
Webbing / stretched armor & Landmarks and skin weights & Stress poses, runtime motion \\
Blocked / floating route & Layout, support, collision & Saved geometry, complete traversal \\
Wrong-facing / hidden actor & Orientation and visibility & Moving anatomy, camera transitions \\
Washed-out / shifted output & Render target and export & Native buffers, independent calibration \\\bottomrule
\end{tabularx}
\end{table}

\gcpara{Bounded iteration.}
The coding agent diagnoses, edits a new revision, and reruns affected consumers. Three distinct consecutive environmental refusals require a source-bound repair plan covering every issue before another preflight. Hard checks remain mandatory; optional polish stops after acceptance. This discipline does not guarantee success within four attempts. CLI auto-repair is limited to bounded exposure, sky, and fog patches; structural and gameplay changes remain agent work.

\gcpara{Recover without repeating valid work.}
Nodes commit named outputs and hashes; SQLite preserves state, remote task IDs, and failures. Configuration and source changes invalidate their dependents. Uncertain paid submissions are not silently repeated. Early capture covers every requested job; exports are reusable only when content, render policy, exporter, job settings, and output hashes match. Final validation still reads all frames. Fresh-source runs exclude previous-case meshes and levels.

\gcpage
\subsubsection{Multimodal Capture and Alignment Verification}
\label{app:observations}
\begin{figure}[H]\centering
\includegraphics[width=\linewidth,height=0.40\textheight,keepaspectratio]{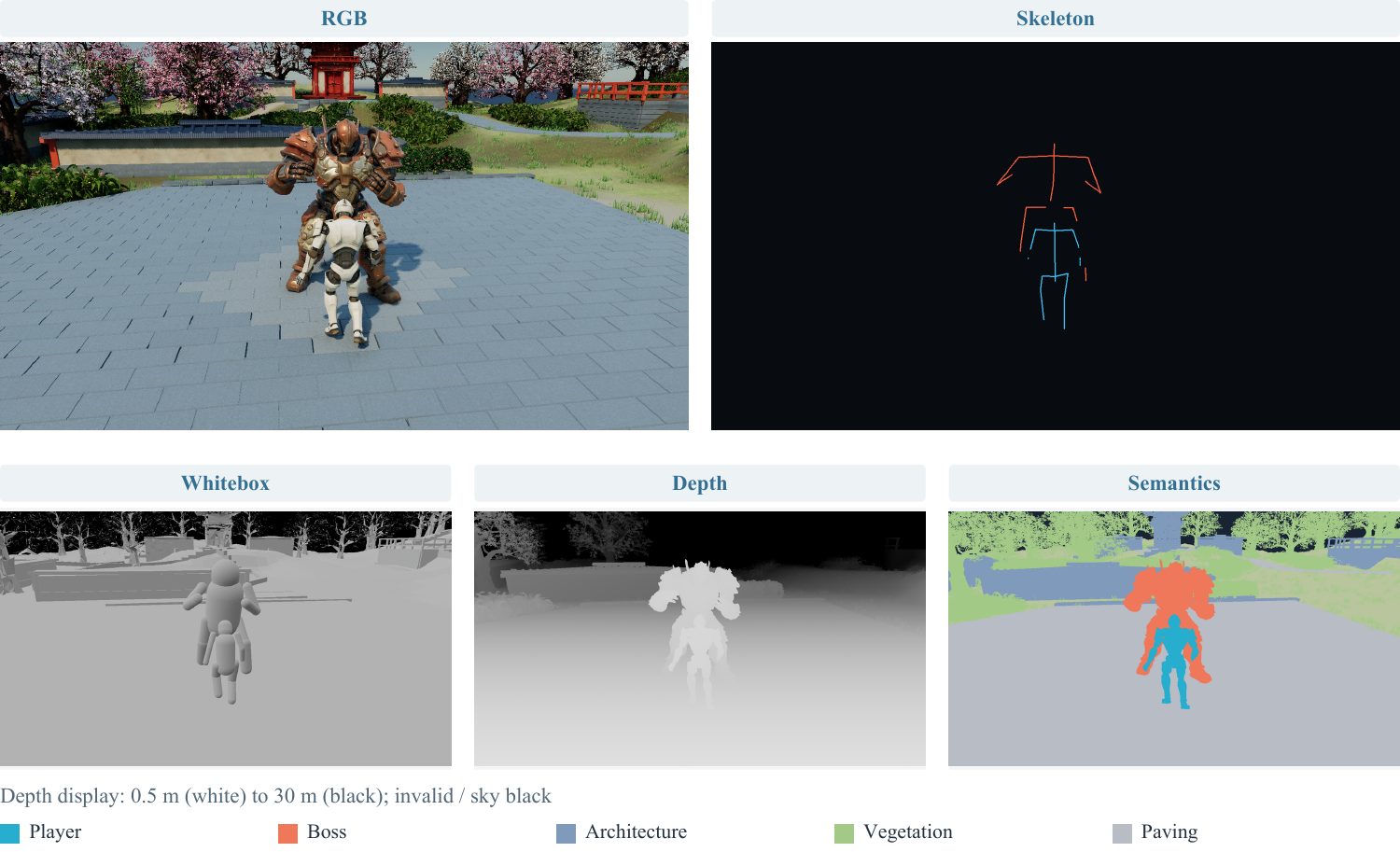}
\caption{\textbf{Five channels from one Sakura frame.} Shared camera and simulation step align RGB, skeleton, whitebox, depth, and semantics. Depth/semantic colors are visualizations; simplified whitebox boundaries may differ from RGB.}\label{fig:app-observations}\end{figure}

\begin{table}[H]\centering\small
\caption{Authoritative observation formats.}\label{tab:app-modalities}
\begin{tabularx}{\linewidth}{P{0.78in}P{1.22in}Y}\toprule
Channel & Stored output & Interpretation \\\midrule
RGB & PNG / native color & HUD-free render with verified transfer \\
Depth & Float32 NPY & Camera-forward $Z$ in metres \\
Semantics & UInt8 PNG & Fixed ontology; lossless label-video decoding \\
Skeleton & Joint / parent JSON & Post-animation joints, projections, visibility \\
Whitebox & PNG / structural buffer & Authored geometry and articulated capsules \\\bottomrule
\end{tabularx}
\end{table}

\gcpara{Synchronization and verification.}
Capture follows animation and camera updates; frame manifests link channels and joints. Warmup is omitted, and temporal AA/TSR, motion blur, and depth of field are disabled. Known-distance geometry independently calibrates projection, depth, visibility, and structural alignment. Final checks compare every export with native buffers and verify skeleton/capsule timing and lossless semantics.

\gcpara{Scope.}
The default profile has three cameras $\times$ two activities, 360 frames each at $640\!\times\!360$ and 60\,Hz simulation; this is not a real-time FPS claim. Each camera view is recorded in a separate run of the same world; within each view, all modalities are synchronized and pixel-aligned. Pairing applies within each camera/activity frame. Full-route testing is separate from these clips.

\section{End-to-End Case Studies}
\label{app:cases}
The following cases illustrate the complete workflow: world design, generated environments, three camera views, exploration and combat, and paired observations. Prompts are concise paraphrases; diagnostic examples are not controlled ablations. RGB panels may be fitted/cropped without aesthetic recoloring; modality rows retain complete common rasters. Depth display spans 0.5--30\,m.

\gcpage
\subsection{Sakura Courtyard}
\label{app:case-sakura}
\begin{figure}[H]\centering
\includegraphics[width=\linewidth,height=0.87\textheight,keepaspectratio]{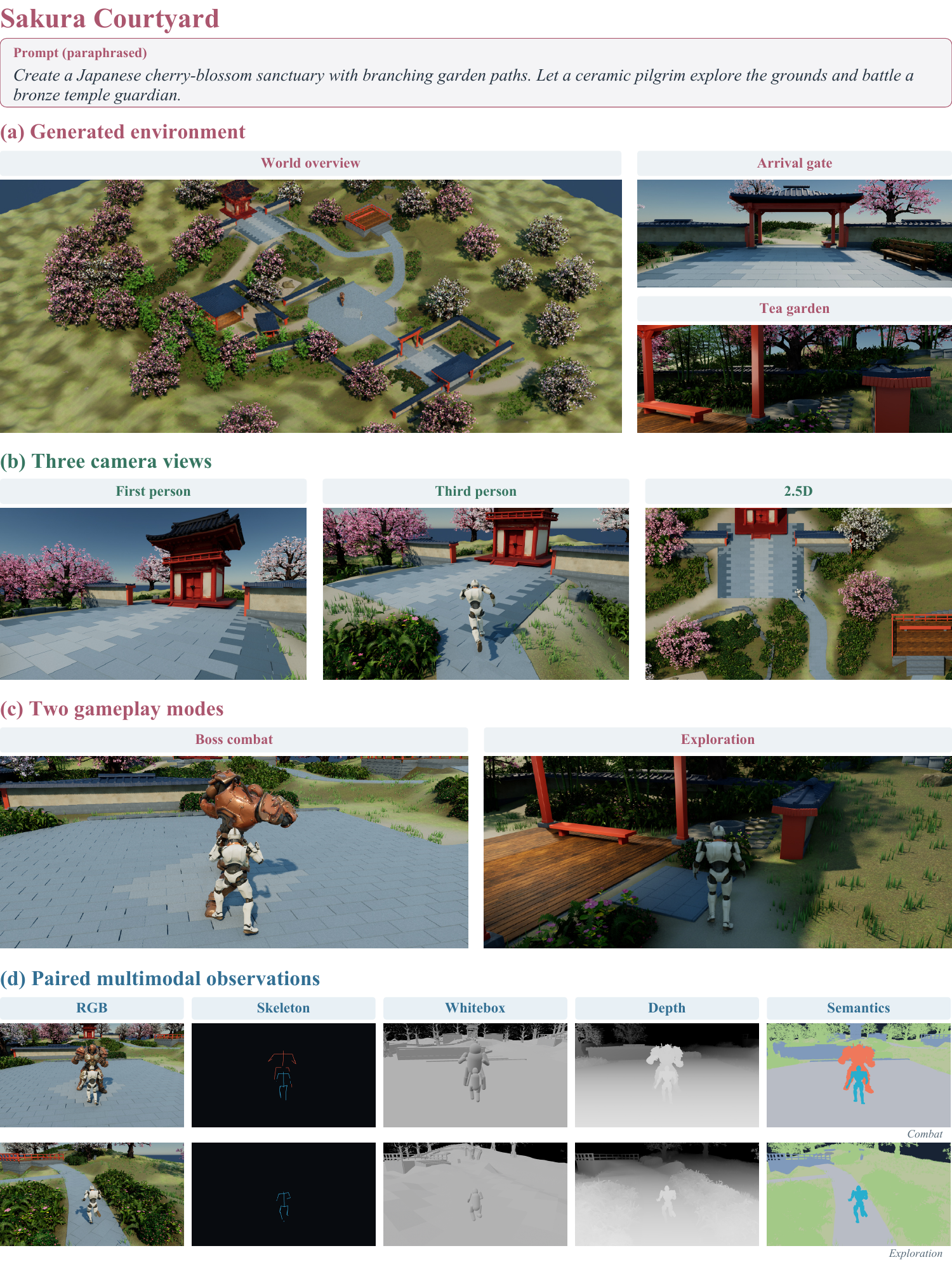}
\caption{\textbf{Sakura Courtyard.} New Japanese environment with inherited character rigs and combat runtime. Each paired row uses frame~0 of a corrected native third-person session; combat and exploration are separate runs. The large combat panel is a separate action sample.}\label{fig:app-sakura}\end{figure}

\gcpage
\subsection{Neon Switchyard}
\label{app:case-neon}
\begin{figure}[H]\centering
\includegraphics[width=\linewidth,height=0.87\textheight,keepaspectratio]{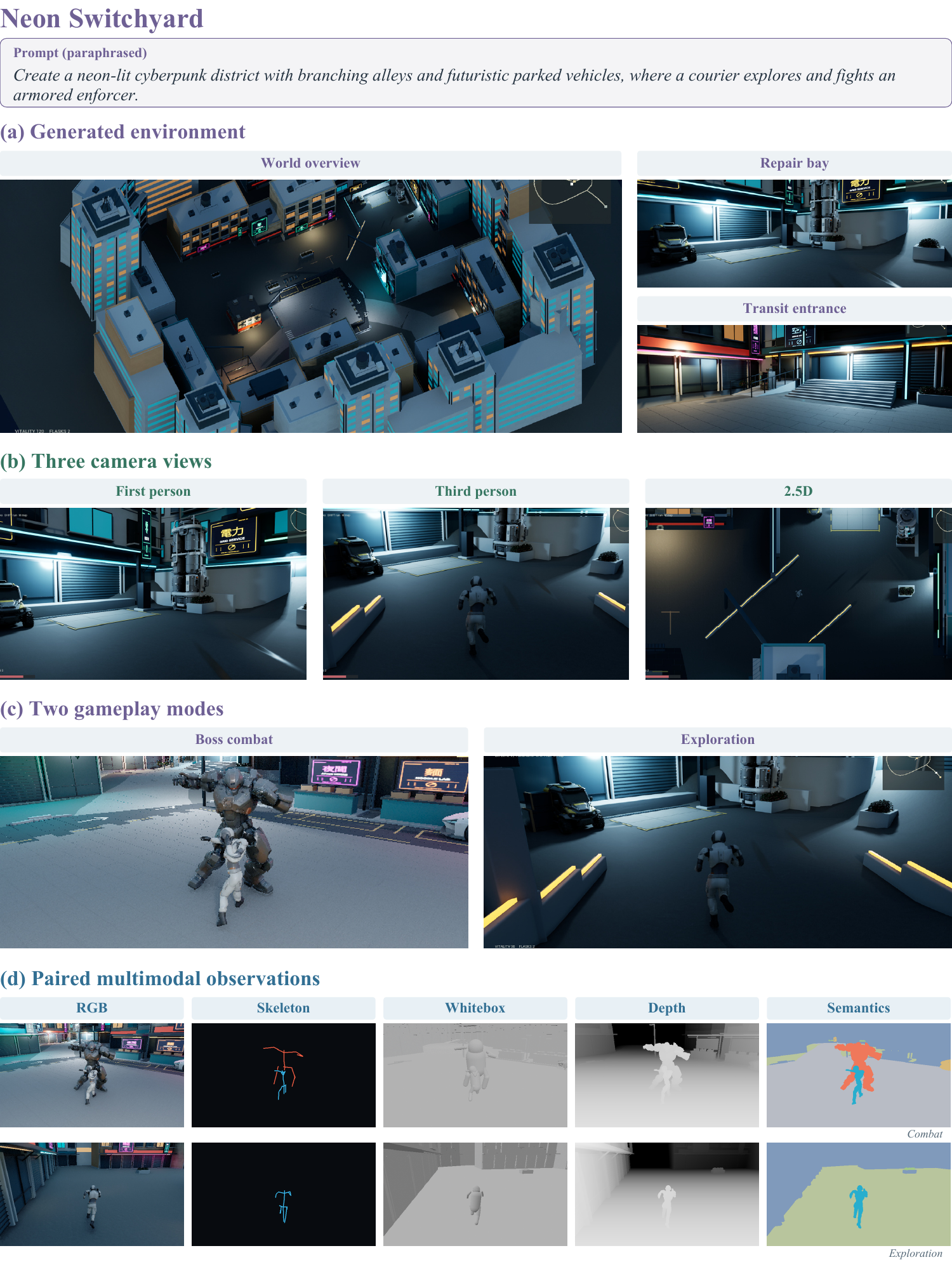}
\caption{\textbf{Neon Switchyard.} Newly generated characters and distinctive urban sources; reviewed external resources were permitted by the case brief. Vehicles are props. Paired third-person rows use combat frame~120 and exploration frame~240; the three views show independently traversed repair-bay captures.}\label{fig:app-neon}\end{figure}

\gcpage
\subsection{Frostwatch Outpost}
\label{app:case-frost}
\begin{figure}[H]\centering
\includegraphics[width=\linewidth,height=0.87\textheight,keepaspectratio]{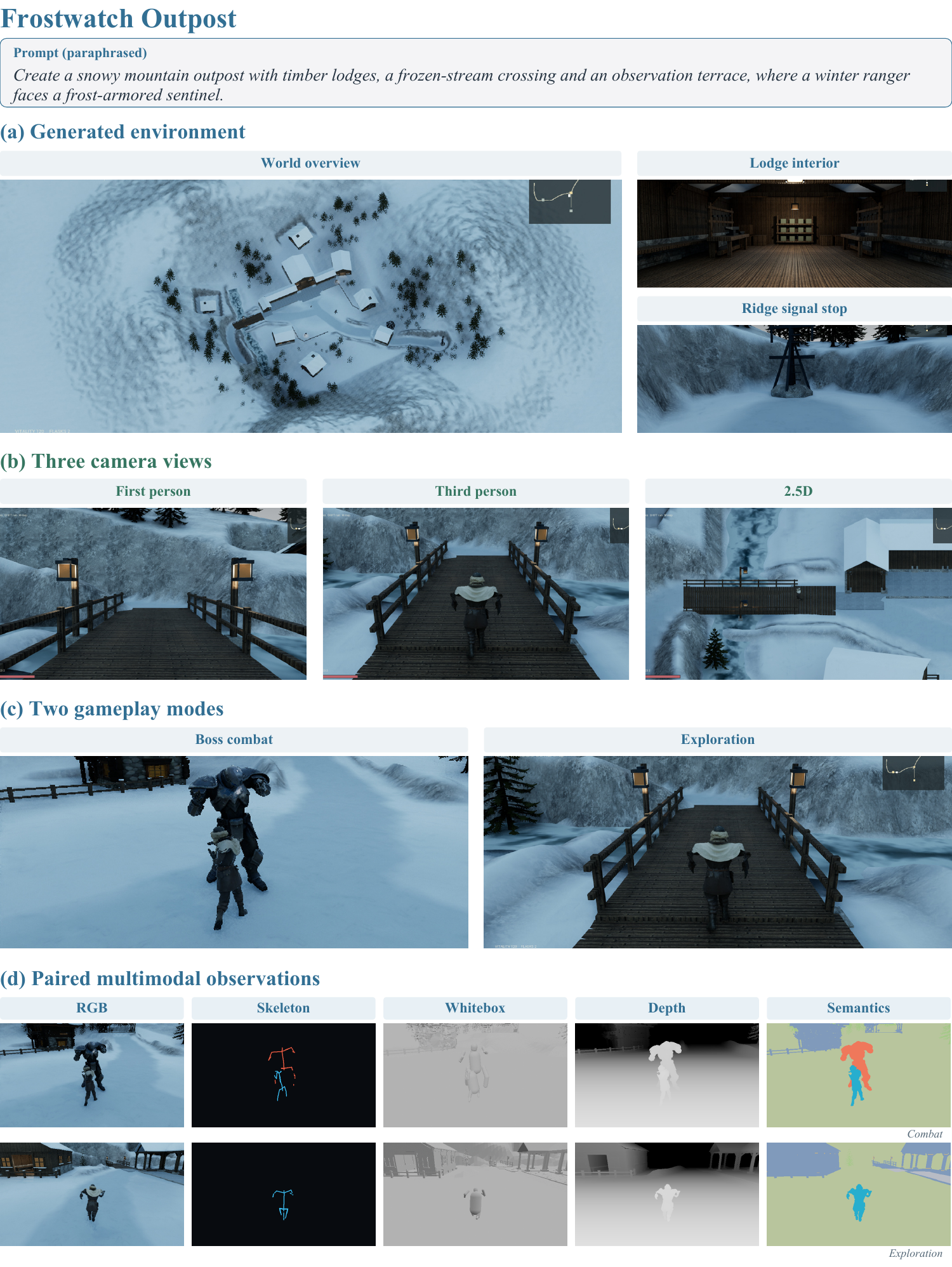}
\caption{\textbf{Frostwatch Outpost.} Recorded fresh-source production, with public PBR and installed motions as dependencies. Paired third-person rows use combat frame~120 and exploration frame~240. Independent stream-crossing views show the connected winter world. These cases are qualitative illustrations and are not part of the benchmark in Section~\ref{sec:experiments}.}\label{fig:app-frost}\end{figure}

\gcpage
\section{Benchmark Evaluation Protocol}
\label{app:benchmark}
\subsection{Rubric and Score Aggregation}
\label{app:evaluation}
The benchmark specification contains ten prompt-defined 3D games with a controllable humanoid, one melee Boss, and connected exploration and combat spaces. All cases share 18 items and fixed dimension weights; case-specific requirements yield 52--59 atomic checks. Table~\ref{tab:app-mdva} separates functioning behavior, required content, readability, and visual quality.

\begin{table}[H]\centering\small
\caption{The four dimensions and all 18 scoring items. Item labels are shortened for presentation.}\label{tab:app-mdva}
\begin{tabularx}{\linewidth}{P{0.85in}P{0.4in}Y}\toprule
Dimension & Weight & Items \\\midrule
M: Core Mechanics & 15\% & M1 player control; M2 player melee; M3 melee Boss; M4 dodging; M5 hit reactions; M6 encounter reset. \\
D: Content Depth & 35\% & D1 area coverage; D2 route structure; D3 actual traversability; D4 required scene content. \\
V: Functional Visuals & 15\% & V1 attack telegraphs; V2 combat outcomes; V3 combat visibility and silhouettes; V4 navigation and terrain. \\
A: Art and Presentation & 35\% & A1 composition and landscape; A2 materials and finish; A3 lighting, color, and atmosphere; A4 characters, animation, and world coherence. \\\bottomrule
\end{tabularx}
\end{table}

\gcpara{Two scoring scales.}
M/D/V checks receive $0$, $0.5$, or $1$: not demonstrated/failed, partially supported, or fully supported. Evidence status distinguishes observed failure from missing coverage. A checks receive integer ratings $r\in\{0,1,2,3,4\}$: clear failure, rough, competent, excellent, or outstanding, normalized as $s=r/4$. Check-specific anchors refine these tiers. Missing art evidence has $r=\mathrm{null}$ and $s=0$, distinct from an observed quality failure. Limited evidence receives a scoped rating, never automatic half credit.

\begin{table}[H]\centering\small
\caption{The 16 equally weighted art checks, grouped by item.}\label{tab:app-art-checks}
\begin{tabularx}{\linewidth}{P{0.35in}Y}\toprule
Item & Atomic checks (in ID order, .1--.4) \\\midrule
A1 & Visual focus/composition; spatial depth; architectural/landscape form; arrangement and density rhythm. \\
A2 & Material quality; surface variation/repetition; seams/contact/grounding; object and architectural finish. \\
A3 & Light shaping/value; palette and warm--cool relationships; time/weather/atmosphere; local light/shadow/reflection control. \\
A4 & Character design; character finish; animation naturalness and dynamic deformation; character--world coherence. \\\bottomrule
\end{tabularx}
\end{table}

\gcpara{Hierarchical aggregation.}
For item $i$ with $n_i$ checks and dimension $d$ with item set $I_d$,
\begin{align}
 q_i &= \frac{1}{n_i}\sum_{j=1}^{n_i}s_{ij}, &
 C_d &= \frac{100}{|I_d|}\sum_{i\in I_d}q_i, \\
 O &= 0.15C_M+0.35C_D+0.15C_V+0.35C_A. &&
\end{align}
All checks remain in the denominator, including unobserved ones. This is not a flat mean of atomic checks. Each A item has four checks, so $C_A=100\sum r/64$, with null ratings contributing demonstrated zero. Evidence coverage is the fraction of checks with readable evidence and never rescales scores. Final 0--100 scores use two-decimal round-half-up, without intermediate rounding.

\gcpara{Relation to GameCraft-Bench.}
Our rubric keeps the M/D/V structure of GameCraft-Bench~\citep{gamecraftbench} and expands the art dimension into four items (A1--A4), including an explicit motion-quality check (A4.3). Because items and anchors differ, our scores are not directly comparable with those reported for GameCraft-Bench. The textual anchors of the A ratings have not been calibrated against human ratings.

\gcpage
\subsection{Playtesting Procedure and Evaluator Prompts}
\label{app:evaluation-prompts}
The protocol separates actual playtesting from evidence-based judgment. Each game has the same six-minute maximum budget: two minutes each for combat/reset, exploration, and visual inspection. Generating-method identities and provisional difficulty labels are withheld from the judge. The blocks below condense the evaluation prompts; the full prompts and per-case checklists are provided in the supplementary material.

\begin{quote}\small
\textbf{Playtesting prompt (condensed).}
Using the supplied case-to-artifact mapping and controls, launch each game and verify its version. With actual player input, test movement, player/Boss attacks, anticipation, dodging an attack, both hit reactions, and reset followed by renewed combat. Traverse the specified routes as the player, including return paths, and inspect required areas, props, characters, surfaces, and lighting. Record screenshots/clips and input logs under the fixed budget. Do not modify the game. Free-camera flight, teleportation, and wall traversal do not demonstrate navigability. Distinguish game failures from evaluation-tool failures; report blocked tests rather than guessing.
\end{quote}

\begin{quote}\small
\textbf{Judge prompt (condensed; the full rubric remains authoritative).}
Evaluate one artifact using the fixed version, \gc{CASE\_INPUT}, \gc{RUN\_REPORT}, \gc{EVIDENCE\_MANIFEST}, and readable visual evidence. Keep all checks and weights. Score each check once over the complete evidence package; include counterevidence rather than selecting the best demo.

Use the M/D/V and A scales in Section~\ref{app:evaluation}. Judge only requested features and observed behavior. Procedural assets, low polygon counts, minimalism, or nonphotorealistic styles are not deductions by themselves. Explain distinct consequences before applying one defect to multiple dimensions.

Inspect representative wide, medium, and close player views. For A4.3, examine both characters in continuous sequences or sufficiently dense temporal samples: poses, weight, timing, transitions, and unintended stretching, reversed joints, collapse, or severe interpenetration. Record player/Boss observations separately, but issue one A4.3 rating. A still image cannot establish animation continuity or defect frequency.

Return JSON with version and artifact identifiers; launch and scoring status; per-check score, evidence status, actual clips and timestamps or frame IDs, observation and reason; A raw rating, next-tier limitation, and scope limitations; item, dimension, and overall scores; evidence coverage; A evidence counts; missing evidence; and at most five principal issues. Never invent observations or timestamps.
\end{quote}

\begin{table}[H]\centering\small
\caption{Execution failures and evidence gaps have different meanings.}\label{tab:app-score-status}
\begin{tabularx}{\linewidth}{P{1.3in}Y}\toprule
Status & Treatment \\\midrule
\gc{build\_failed} & Confirmed inability to enter a renderable game scene: overall 0; dimension scores null; no invented check scores. \\
\gc{insufficient\_input} & Unknown launch status or wholly unreadable evidence: aggregates null; record missing inputs. \\
\gc{scored\_with\_gaps} & Otherwise scoreable, but any check is unobserved or any A check has limited scope; retain all denominators. \\\bottomrule
\end{tabularx}
\end{table}

\gcpara{Across cases.}
Average case totals equally, including confirmed build failures as zero. Missing-evidence cases remain unevaluated and prevent a complete ten-case claim. Report evaluated counts, failures, per-case coverage, and M separately. Dimension means use only artifacts with component observations and disclose their sample count. The protocol recommends a fixed judge version and human-reference calibration before formal comparison; report the judge configuration and calibration status alongside results.

\par\clearpage
\endgroup